\documentclass[aps,prd,nofootinbib,twocolumn,superscriptaddress,preprintnumbers,balancelastpage,longbibliography]{revtex4-1}

\usepackage{placeins}
\usepackage{amsmath,amssymb,mathtools,bm}
\usepackage{lipsum}
\usepackage{comment}
\usepackage{gensymb}
\usepackage{physics}
\usepackage{dsfont}
\usepackage{cancel}

\usepackage{tablefootnote}
\usepackage{graphicx, color, hepunits}
\usepackage[dvipsnames]{xcolor}
\usepackage{float}
\usepackage{multirow}
\usepackage{pifont}

\usepackage[colorlinks=true
,urlcolor=purple
,anchorcolor=blue
,citecolor=blue
,filecolor=magenta
,linkcolor=blue
,menucolor=blue
,linktocpage=true
]{hyperref}

\usepackage[utf8]{inputenc}
\usepackage[english]{babel}
\usepackage{soul}

\usepackage[normalem]{ulem}

\restylefloat{table}

\usepackage{booktabs}
\usepackage{caption}
\DeclareCaptionJustification{flushleftjust}{\leftskip=0pt\rightskip=0pt\parfillskip=0pt plus 1fil\relax}
\providecommand{\dd}{}\renewcommand{\dd}{\mathrm{d}}

\providecommand{\tr}{}\renewcommand{\tr}{\mathrm{tr}}
\providecommand{\ann}{}\renewcommand{\ann}{\mathrm{ann}}

\begin{document}

\title{A gravitational-wave background from the QCD axion: transition lines from self-gravitating superradiant clouds}

\author{Joshua N. Benabou}
\email{joshuabenabou@nyu.edu}
\affiliation{Center for Cosmology and Particle Physics, Department of Physics, New York University, New York, NY 10003, USA}

\date{\today}

\begin{abstract}
Gravitational self-interactions can deplete the fastest-growing level of a superradiant axion cloud around a rotating black hole (BH), suppressing the annihilation signal expected in ground-based gravitational-wave (GW) searches. In this work, we show that the axion's self-gravity (SG) also generates a GW signal from transition lines, in the deci-hertz band, $\sim10^3$ times below the frequency of the suppressed annihilation signal. We calculate the transition-line radiation from a superradiant cloud of the QCD axion. This emission comes mostly from a sequence of $n44\to322$ lines as higher levels become populated. We establish that the population of BHs throughout cosmic history produces a stochastic GW background at $0.01$–$30\,$Hz with $h^2\Omega_{\rm GW}\lesssim 2\times10^{-10}$. We demonstrate that this signal is detectable by the proposed space-based GW observatories DECIGO and BBO for QCD axion masses from $\simeq2\times10^{-13}\,$eV up to $\sim6\times10^{-12}\,$eV, and up to $\sim 10^{-11}\,$eV if relativistic corrections remain modest. In this case the ground-based Einstein Telescope and Cosmic Explorer could also detect the background for masses $3\times10^{-12}\lesssim m_a\lesssim10^{-11}\,$eV. The transition signal thus recovers the mass range in which SG suppresses the expected Advanced LIGO annihilation signal, and could probe unconstrained masses almost twice as large as those constrained by BH spins.
\end{abstract}
\maketitle

\tableofcontents

\clearpage
\section{Introduction}\label{dh:sec:intro}
\begin{figure*}[t]
\centering
\includegraphics[width=\textwidth]{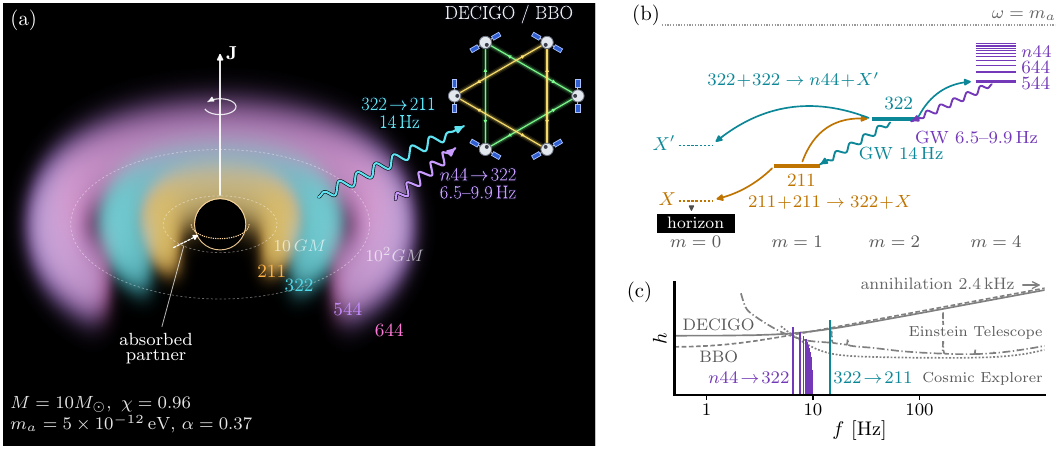}
\caption{Transition lines from self-gravitating superradiant clouds of the QCD axion field, for a BH of mass $M=10M_\odot$ and spin $\chi=0.96$, and an axion mass $m_a=5\times10^{-12}\,$eV.
\textit{(a)} Cutaway of the hydrogenic clouds, with densities normalized separately and radius displayed as $(r/a_0)^{0.42}$ ($a_0=GM/\alpha^2$). In the upper right, we depict the two co-located triangular units of DECIGO or BBO receiving the $n44 \to 322$ and $322 \to 211$ lines.
\textit{(b)} Energy levels of the cloud, showing scattering due to SG and transition radiation.
\textit{(c)} Transition frequencies (vertical, line heights are schematic) and DECIGO, BBO, Einstein Telescope and Cosmic Explorer noise shapes (gray). The arrow marks the annihilation lines, which lie above this band, at $\simeq2.4\,$kHz.}
\label{dh:fig:hero}
\end{figure*}

Axions are well-motivated extensions of the Standard Model (SM). The quantum-chromodynamics (QCD) axion solves the strong $CP$ problem and is a candidate for the dark matter of our Universe~\cite{Peccei:1977hh,Peccei:1977ur,Weinberg:1977ma,Wilczek:1977pj,Benabou:2025viy}. Moreover, high-quality QCD axions arise naturally in string compactifications~\cite{svrcek_witten,string_axiverse,Kamionkowski:1992mf}.
Together, string theory and grand unification point toward a QCD axion mass in the range $10^{-11} \lesssim m_a \lesssim 10^{-8}$\,eV~\cite{Benabou:2025kgx,Benabou:2026jtv,svrcek_witten}, with the upper bound also supported by bottom-up unitarity arguments~\cite{Benabou:2025kgx}. 
A particularly motivated target in this range is the model-independent (MI) QCD axion of heterotic string theory, with mass $m_a\simeq6\times10^{-10}\,\mathrm{eV}$~\cite{svrcek_witten,Benabou:2026jtv,Benabou:inprep_heterotic}.
Remarkably, lumped-element detectors such as ABRACADABRA and DMRadio~\cite{abracadabra,dmradio_50l_status,dmradio_50l_cryo,dmradio_m3,dmradio_m3_em,dmradio_gut,dmradio_core,Benabou:2022qpv,Benabou:2026imc}, heterodyne superconducting radio-frequency cavities~\cite{Berlin:2019ahk,Lasenby:2019prg,Berlin:2020vrk}, and potentially nuclear spin precession (CASPEr-Electric)~\cite{Budker:2013hfa,Aybas:2021nvn} can probe the QCD axion with DFSZ-strength coupling at or above the MI mass~\cite{Benabou:2026imc}. 

On the other hand, QCD axions much lighter than this scale appear more difficult to realize. 
The QCD axion mass $m_a$ and decay constant $f_a$ are related via~\cite{qcd_mass}
\begin{equation}
m_a=5.7\,\mu\mathrm{eV}\,
\bigg(\frac{10^{12}\,\mathrm{GeV}}{f_a}\bigg)\,.
\label{dh:eq:qcd}
\end{equation}
Thus, $m_a\lesssim10^{-11}\,$eV would require a decay constant near the Planck scale, $f_a\gtrsim6\times10^{17}\,$GeV, whereas explicit string compactifications typically give $f_a\lesssim (\mathrm{few}) \times 10^{16}\,$GeV and do not readily produce decay constants near the Planck scale~\cite{svrcek_witten,Banks:2003sx,Benabou:2025kgx}. Independently of string theory or grand unification, the axion weak gravity conjecture (WGC)~\cite{Arkani-Hamed:2006emk,Rudelius:2015xta,Heidenreich:2015wga,Heidenreich:2021yda,Harlow:2022ich,Etheredge:2026rio} suggests that such light axions are
disallowed in any consistent theory of quantum gravity. The WGC states that an axion must have some instanton coupled to it whose action satisfies $S_{\rm inst}\lesssim M_{\rm Pl}/f_a$, up to an unknown $\mathcal{O}(1)$ factor.
For the QCD axion, the relevant instanton is that of QCD, with $S_{\rm inst}=8\pi^2/g^2$. Evaluating the gauge coupling $g$ at a high scale, with $g^2/4\pi\simeq1/25$, gives $f_a\lesssim 1.5\times10^{16}\,$GeV ($m_a\gtrsim3.7\times10^{-10}\,$eV)~\cite{Reece:2023czb}.
Wormhole arguments have recently put the WGC, including its $\mathcal{O}(1)$ coefficient, on more solid footing~\cite{DiUbaldo:2026rly,Maldacena:2026wdb}, resulting in a potentially weaker bound $f_a\lesssim3.9\times10^{17}\,$GeV, i.e., $m_a\gtrsim1.5\times10^{-11}\,$eV~\cite{DiUbaldo:2026rly}.
Searches for QCD axions at or below $10^{-11}\,$eV therefore test these expectations directly: a detection there would challenge our current understanding of quantum gravity.

Searching for the QCD axion in this mass range is challenging as the axion coupling to the SM is highly suppressed. Black hole (BH) superradiance (SR), however, offers a unique 
probe which relies on gravity alone~\cite{zeldovich,press_teukolsky,starobinsky,ddr,detweiler,string_axiverse,arvanitaki_dubovsky,brito_review}. The SR effect is as follows: a light bosonic field can occupy bound levels around a BH, forming a ``gravitational atom''. The occupation numbers of levels with certain quantum numbers $n\ell m$ are amplified as the axion field extracts rotational energy and angular momentum from the BH, building a macroscopic cloud and spinning the BH down~\cite{arvanitaki_dubovsky,brito_review}. The cloud can also emit continuous gravitational waves (GWs) through particle annihilations~\cite{arvanitaki_dubovsky,yk,brito_signals} or transitions~\cite{bgls,omiya,collaviti,peng,csw} between levels. Annihilations release rest energy, while transitions release the smaller difference of binding energies~\cite{abh}. 

These processes motivate searches for continuous GW around isolated BHs and merger remnants, as well as for the stochastic GW background of unresolved clouds~\cite{abh,arvanitaki_mergers,brito_signals,brito_stochastic,isi,zhu_cw,tsukada,lvk_cw,palomba,sun_cw,blas_aipop}. Searches for the annihilation signal in LIGO--Virgo data have excluded scalar masses of $\sim10^{-13}$--$10^{-12}\,$eV, depending on the assumed BHs, cloud ages, and cloud evolution~\cite{tsukada,palomba,sun_cw,lvk_cw}. Through the spin-down effect, BH spin measurements of X-ray binaries~\cite{abh,stott_marsh,stott,hoof,wm} and from GW events~\cite{ng,nsw,caputo_gw231123,khalaf} offer a complementary probe of light bosons. Using mainly the spins of the X-ray binaries Cyg~X-1 and GRS~1915+105, Ref.~\cite{wm} excludes axion masses $\sim2\times10^{-13}$--$6\times10^{-12}\,$eV for weak self-coupling, subject to large systematic uncertainties in the disk modeling used to infer these spins. GW spin measurements avoid these systematics and are likely the more robust probe, at the cost of larger statistical uncertainties. The GWTC-5 catalog excludes $1.7\times10^{-14}\lesssim m_a\lesssim3.3\times10^{-12}\,$eV at $95\%$ credibility~\cite{nsw}, extending the previous limits of Refs.~\cite{ng,caputo_gw231123}.

Self-interactions, e.g., from the quartic term $\mathcal{L}\supset\frac{\lambda}{4!}a^4$ with $\lambda\propto m_a^2/f_a^2$, can prevent the superradiant buildup of a cloud~\cite{arvanitaki_dubovsky,bgls}. In this work we focus on the QCD axion, which at these masses has $f_a\gtrsim6\times10^{17}\,$GeV~\cite{qcd_mass}, large enough that the quartic self-interaction can be neglected~\cite{bgls,fr,bgsw}. On the other hand, Refs.~\cite{fr,bgsw} recently pointed out that the scalar's self-gravity (SG) provides an irreducible source of self-interaction which has a significant effect on cloud evolution. In particular, Ref.~\cite{fr} established that SG transfers particles between bound levels through a gravitational analog of the atomic Auger effect, whereby two cloud particles scatter through their mutual gravitational potential: one moves to a different bound level, while its partner either falls into the BH or escapes to infinity, carrying off the energy difference. The dominant process, $211+211\to322+\mathrm{BH}$, depletes 211, the fastest-growing level. 

Importantly, this depletion suppresses the continuous GW signal from annihilation, such that it goes below the reach of current ground-based searches. For the Galactic BH populations of Ref.~\cite{bgls} at Advanced LIGO~\cite{aligo} design sensitivity, Ref.~\cite{fr} finds that the expected number of detectable 211 annihilation lines is below $0.05$, in lieu of $\sim 10^4$ were SG not accounted for. SG also changes the spin-down: 322-driven spin-down begins earlier but proceeds more slowly~\cite{fr}, so spin constraints that invoke 322 and higher levels also need to be revisited.

In this work, we point out that SG also makes these clouds radiate GWs through transitions between their levels, in the deci-hertz band. This is two to three orders of magnitude below the hundreds of Hz to kHz at which ground-based detectors have searched for the annihilation signal~\cite{tsukada,sun_cw,palomba,lvk_cw}. First, while SG keeps the 211 and 322 levels coexisting~\cite{fr,bgsw}, they radiate a weak $322\to211$ line. Once the 211 cloud has depleted, the 322 level populates higher levels, $n44$ with $\ell=m=4$, through $322+322\to n44+{\rm BH}$, a fast scattering because its partner falls into the BH as an $s$ wave. This generates a ladder of $n44\to322$ lines, which, as mass-quadrupole transitions, radiate strongly and carry most of the emitted energy (see Fig.~\ref{dh:fig:hero}).

Summed over the BHs formed throughout cosmic history, the lines of individual extragalactic clouds, nearly all too faint to detect individually, form a stochastic GW background. We compute this background by evolving each cloud from the birth mass and spin of its BH and integrating the GW emission over the BH formation history. We follow each cloud until a further level, 433, grows, after which many more channels open. The GW signal a priori depends on uncertain properties of the BH population. The natal spins of isolated BHs are poorly constrained, while the BH mass distribution depends on the metallicity of star formation across cosmic time and on the lightest and heaviest BHs that stars can form. We therefore test how our results change as we vary each of these ingredients.

Most of the GW signal lies in the deci-hertz band, which is particularly well suited to detecting stochastic backgrounds. For a given strain sensitivity, the noise in $\Omega_{\rm GW}$ scales as $f^3$, so a background at $\sim1\,$Hz can be detected with $\Omega_{\rm GW}$ $\sim10^9$ times smaller than at the $\sim1\,$kHz of ground-based detectors such as LIGO. The band also lies above the acceleration noise and the white-dwarf confusion noise that limit millihertz detectors such as LISA~\cite{robson,Nelemans:2001hp,Ruiter:2007xx,crowder_cornish}. No GW observatories currently exist in the deci-hertz band, though the space-based DECi-hertz Interferometer Gravitational-wave Observatory (DECIGO)~\cite{seto_decigo,sato_decigo,kawamura_decigo,komori_decigo,yagi} and the Big Bang Observer (BBO)~\cite{phinney_bbo,crowder_cornish,harry_bbo,corbin_cornish} have been proposed to cover this frequency interval. DECIGO and BBO each contain two co-located triangular constellations with independent instrumental noise. A stochastic background can thus be detected by cross-correlating their data so that the noise averages out over the observing time, while the background, common to both, remains.

\begin{figure*}[t]
\centering
\includegraphics[width=0.8\textwidth]{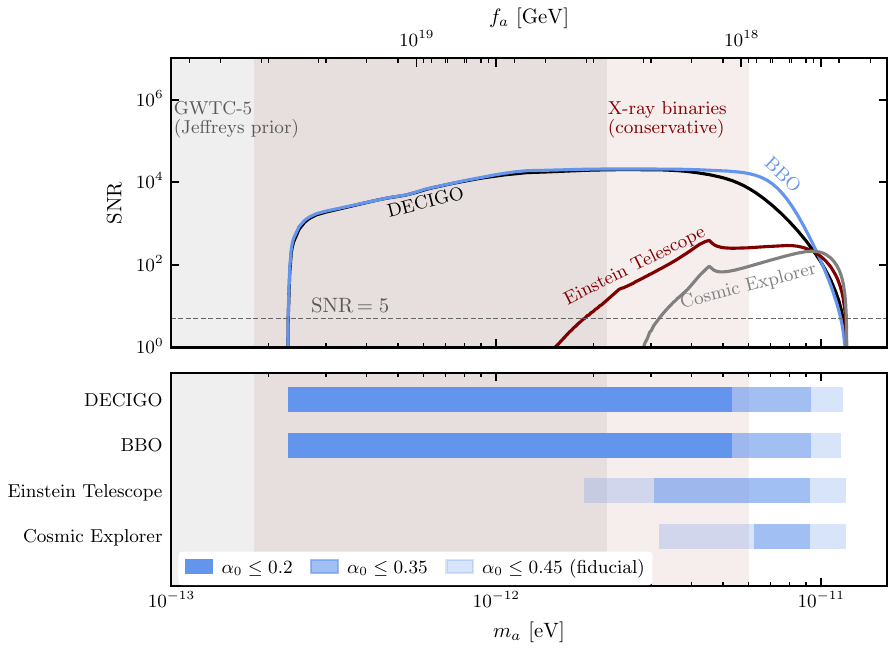}
\caption{Projected sensitivity of DECIGO, BBO, Einstein Telescope and Cosmic Explorer to the extragalactic transition-line GW background. \textit{Top}: cross-correlation SNR, with the cosmic population of clouds born at $\alpha_0\le0.45$.
The top axis gives the QCD axion decay constant corresponding to each mass. \textit{Bottom}: mass ranges in which the background would be detected ($\mathrm{SNR}\ge5$). From dark to light, we shade the mass ranges associated with emission only from clouds with $\alpha_0\le0.2$, $\alpha_0\le0.35$, and all clouds with $\alpha_0\le0.45$. For Einstein Telescope and Cosmic Explorer, restricting $\alpha_0$ also raises the lower edge, since at low masses only clouds with large $\alpha_0$ emit in their frequency band. We also show conservative spin-down constraints from the GWTC-5 catalog~\cite{nsw}, and from X-ray binaries~\cite{wm} (shaded).}
\label{dh:fig:bkgreach}
\end{figure*}

For our fiducial cosmological BH population, we show that this background reaches $h^2\Omega_{\rm GW}\simeq2.2\times10^{-10}$, and that DECIGO and BBO would detect it from $m_a\simeq2.3\times10^{-13}$ to $\sim1.2\times10^{-11}\,$eV, if BHs as light as $\sim5M_\odot$ form (with birth spins distributed uniformly between 0 and 1). In addition, we demonstrate that the proposed ground-based detectors Cosmic Explorer~\cite{ce_horizon} and Einstein Telescope~\cite{et_science_2025} could detect it for masses $3\times10^{-12}\lesssim m_a\lesssim10^{-11}\,$eV. These ranges and the upper edge for DECIGO and BBO hold provided relativistic corrections to the leading-order SG scattering rates stay modest, as we discuss. In Fig.~\ref{dh:fig:bkgreach}, we show the cross-correlation signal-to-noise ratio (SNR) of DECIGO, BBO, Einstein Telescope and Cosmic Explorer as a function of $m_a$, together with the mass ranges in which the background would be detected. Importantly, this covers the masses, $3\times10^{-13}\lesssim m_a\lesssim3\times10^{-12}\,$eV, at which Advanced LIGO would have been expected to detect 211 annihilation lines if SG were neglected~\cite{fr} (up to $\sim10^{-11}\,$eV with higher levels or lighter BHs~\cite{ellis}). Moreover, our projected reach extends to twice the largest mass tentatively excluded by the spin-down constraints discussed above.

This article is organized as follows. In Sec.~\ref{dh:sec:review} we review the SR cloud evolution with gravitational self-interaction. We discuss the GW emission from transition lines, and compare it with the annihilation signal, in Sec.~\ref{dh:sec:radiation}. In Sec.~\ref{dh:sec:background} we compute the stochastic GW background from the cosmic BH population. We then forecast its detectability with DECIGO and BBO in Sec.~\ref{dh:sec:noise}, and with Einstein Telescope and Cosmic Explorer in Sec.~\ref{dh:sec:ground}.
In Sec.~\ref{dh:sec:related} we compare our projected QCD axion mass reach with spin-down constraints. We conclude in Sec.~\ref{dh:sec:discussion}. Technical details are given in the appendices.

\section{Superradiant clouds with self-gravity}
\label{dh:sec:review}

Let us begin by reviewing the evolution of SR levels and the effect of gravitational self-interactions. We focus on the 211 and 322 levels, whose coexistence produces the long-lived $322\to211$ line and sets the starting point of the later cascade to higher levels. We first give the energies and SR growth rates of the 211 and 322 levels, then describe the gravitational scatterings that sustain their coexistence.

\subsection{Levels and growth}
We focus on the QCD axion field $\phi$, minimally coupled to gravity, and whose mass we denote by $\mu=m_a$. We consider the axion cloud evolution in the vicinity of a BH of mass $M$ and angular momentum $J$. It follows that the BH spin is $\chi=J/(GM^2)$, and the horizon radius is $r_+=GM\widetilde r_+$, with $\widetilde r_+=1+\sqrt{1-\chi^2}$. The angular velocity at the horizon is then $\Omega_H=\chi/(2r_+)$. We also define the gravitational fine-structure constant $\alpha=GM\mu$.

The axion cloud levels then correspond to the eigenmodes solving the Klein--Gordon equation $(\nabla^\mu\nabla_\mu-\mu^2)\phi=0$, with $g^{\mu\nu}$ given by the Kerr BH metric.
For small $\alpha$, these modes are hydrogen-like, organized by principal, orbital, and azimuthal quantum numbers $n,\ell,m$. We keep these labels at larger $\alpha$, where relativistic corrections distort the modes~\cite{dolan,Baumann:2018vus}.
Each mode is quasi-bound, $\phi\propto e^{-i\omega t}$, with a complex frequency $\omega=\omega_{n\ell m}+i\Gamma_{n\ell m}/2$. Its real part $\omega_{n\ell m}$ is the energy of the level. Accounting for spin-independent fine structure, it is~\cite{spectra}
\begin{align}
\frac{\omega_{n\ell m}}{\mu}
 &=1-\frac{\alpha^2}{2n^2}+\alpha^4 F_{n\ell}+\mathcal{O}(\alpha^5).
\label{dh:eq:levels}
\end{align}
The $\alpha^2$ term is the hydrogenic Bohr energy, and $F_{n\ell}$ is the fine-structure correction.

When $\Gamma_{n\ell m}=2\operatorname{Im}\omega>0$, the number of particles in the level grows exponentially by extracting energy and angular momentum from the rotating BH, with $|\phi|^2\propto e^{\Gamma_{n\ell m}t}$. This is SR. At leading order in $\alpha$, matching the hydrogen-like solution far from the BH onto the solution near the horizon gives~\cite{detweiler,brito_review}
\begin{align}
\Gamma_{n\ell m}&=4\widetilde r_+ A_{n\ell}g_{\ell m}
 (m\Omega_H-\omega_{n\ell m})\alpha^{4\ell+5},\nonumber\\
A_{n\ell}&=\frac{2^{4\ell+1}(n+\ell)!}{n^{2\ell+4}(n-\ell-1)!}
 \left[\frac{\ell!}{(2\ell)!(2\ell+1)!}\right]^2,\nonumber\\
g_{\ell m}&=\prod_{k=1}^{\ell}
 \left[k^2(1-\chi^2)+(m\chi-2r_+\omega_{n\ell m})^2\right].
\label{dh:eq:sr}
\end{align}
The factor $A_{n\ell}$ comes from the far solution and measures how much of the bound wavefunction reaches the BH,
while $g_{\ell m}$ arises from the near solution and sets how readily the horizon absorbs the mode.

A level grows only while it rotates more slowly than the horizon, $\omega_{n\ell m}<m\Omega_H$. Otherwise its rate $\Gamma_{n\ell m}$ is negative and the BH absorbs it~\cite{brito_review}. A growing level therefore spins the BH down until this condition saturates. Approximating $\omega_{n\ell m}\simeq\mu$, the growth of the 211 and 322 levels stops once the spin has dropped to the threshold values
\begin{equation}
\chi_1\simeq\frac{4\alpha}{1+4\alpha^2},\qquad \chi_2\simeq\frac{2\alpha}{1+\alpha^2},
\label{dh:eq:thresholds}
\end{equation}
respectively. Since $\chi_2<\chi_1$, 322 keeps growing after 211 has spun the BH down to $\chi_1$, so the two levels fill in sequence.

\subsection{Cloud evolution with self-gravity}
As recently emphasized in Refs.~\cite{fr,bgsw}, the cloud's self-gravity lets two scalar particles scatter off each other, in analogy with the Auger effect in atoms, where a bound electron drops to a deeper vacancy level and the released energy ejects a second electron. Here, in $322+322\to211+\infty$ one particle falls to the more tightly bound 211 level and the released binding energy unbinds its partner, which escapes to infinity. In $211+211\to322+\mathrm{BH}$ one particle is promoted to 322 while its partner is sent into the horizon and absorbed. Together these processes transfer particles between the two levels without any nongravitational self-interaction. We neglect the axion's quartic self-interaction throughout. As we later discuss (Sec.~\ref{dh:sec:quartic}), for the QCD axion this is justified.

In both processes, the particles scatter through the cloud's Newtonian potential. The cloud also pulls on the BH, which falls freely in this potential, so in the BH frame only its tidal part drives the scattering. The flux of the second particle's wave into the horizon or out to infinity gives the rate coefficients $\Gamma_H$ ($\Gamma_\infty$) of absorption (escape). At leading order in $\alpha$ they are~\cite{fr}
\begin{align}
\Gamma_H&=c_H\,\widetilde r_+G^2\mu^5\alpha^3,\nonumber\\
\Gamma_\infty&=c_\infty\,G^2\mu^5,
\label{dh:eq:scattering}
\end{align}
where $c_H\simeq0.0668$ and $c_\infty\simeq5.64\times10^{-3}$.

The two levels and the BH then evolve through four processes: SR growth (or, below a level's threshold, absorption by the BH), the SG absorption and escape scatterings, pair annihilation into GWs, and the $322\to211$ GW transition. Let us denote by $N_i$ the number of particles in level $i$, normalized such that the level carries mass $\simeq\mu N_i$. For particle occupations $N_1\equiv N_{211}$ and $N_2\equiv N_{322}$, the absorption and escape processes occur at the rates
\begin{equation}
\mathcal H=\Gamma_HN_1^2(N_2+1),\qquad
\mathcal E=\Gamma_\infty N_2^2(N_1+1).
\label{dh:eq:events}
\end{equation}
Let $\Gamma_i$ be the SR rate of level $i=1,2$, and $\Gamma_i^{\ann}$ its pair-annihilation coefficient (which we specify later, see \eqref{dh:eq:sideband}). Then starting each level with one particle, with the BH at its birth mass $M_0$ and spin $\chi_0$, the system evolves as~\cite{fr}
\begin{align}
\dot N_1&=\Gamma_1N_1-2\mathcal H+\mathcal E
                 -2\Gamma_1^{\ann}N_1^2+R_{\tr},\nonumber\\
\dot N_2&=\Gamma_2N_2+\mathcal H-2\mathcal E
                 -2\Gamma_2^{\ann}N_2^2-R_{\tr},\nonumber\\
\dot M&=-\mu(\Gamma_1N_1+\Gamma_2N_2)+\mu\mathcal H,\nonumber\\
\dot J&=-(\Gamma_1N_1+2\Gamma_2N_2) \,,
\label{dh:eq:ode}
\end{align}
where $R_{\tr}$ corresponds to the $322\to211$ transition. The transition moves particles at the rate $R_{\tr}=P^{322\to211}_{\tr}/\Delta\omega$, with $P^{322\to211}_{\tr}$ the radiated power and $\Delta\omega$ the energy of the emitted graviton. 

\subsection{Attractor regime}
\label{dh:sec:attractor}
Once the 211 level has spun the BH down to its threshold spin, it stops growing. From then on, the scattering $211+211\to322+\mathrm{BH}$ adds particles to 322 at the rate $\mathcal H$, while $322+322\to211+\infty$ removes them at the rate $2\mathcal E$. The system is therefore driven to an attractor solution where 322 gains and loses particles at nearly equal rates, $\mathcal H\simeq2\mathcal E$~\cite{fr}.\footnote{A similar attractor arises when quartic self-interactions mediate these transfers~\cite{bgls}.} For macroscopic occupations, $N_i+1\simeq N_i$, so this balance also fixes the ratio $\eta=N_2/N_1=\Gamma_H/(2\Gamma_\infty)$ from \eqref{dh:eq:events}. When the annihilation of both levels, residual 211 absorption, and the SR growth of 322 are negligible, the system reduces to $\mathrm dN_1/\mathrm dt\approx-3\mathcal E$. Thus, at leading order in small $\eta$ and fixed BH parameters, we have
\begin{align}
N_1(t)&\simeq\frac{N_{10}}{\sqrt{1+t/\tau}},\qquad
N_1N_2\simeq\frac{1}{3\Gamma_H(t+\tau)}\,,
\label{dh:eq:tail}
\end{align}
where $N_{10}$ is the 211 occupation at the onset of the attractor regime and the time after which it begins to deplete is given by 
$\tau=(2\Gamma_\infty)/(3\Gamma_H^2N_{10}^2)$.
Equation~\eqref{dh:eq:tail} neglects finite $\eta$ and the slow decline of the BH spin as it tracks the 211 threshold.
The long-lived balance described above exists only for $\alpha_0\lesssim0.2$. At larger couplings, the fast transfer into 322 ends the balance almost as soon as it begins.

\begin{figure}[t]
\centering
\includegraphics[width=\columnwidth]{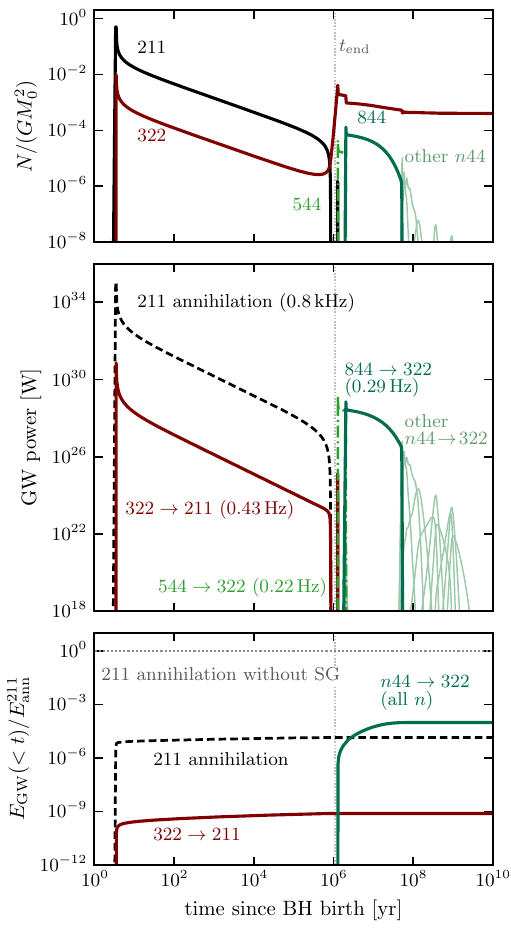}
\caption{Evolution and GW emission of a single BH cloud for $\mu\simeq1.7\times10^{-12}\,$eV, $M_0=10M_\odot$ and natal spin $\chi_0=0.9$ ($\alpha_0=0.125$). \textit{Top}: occupations of 211 (black), 322 (maroon), 844 and 544 (green) and the other $n44$ levels (light green). We mark the end of the attractor regime at $t=t_{\rm end}$ (dotted). \textit{Middle}: power radiated in the corresponding transition lines, and by 211 annihilation including SG (dashed). We indicate the line frequencies. \textit{Bottom}: energy radiated up to time $t$, in units of the energy $E^{211}_{\rm ann}$ that 211 annihilation would radiate without SG, \eqref{dh:eq:e211} (dotted).}
\label{dh:fig:emission}
\end{figure}

Once the SR growth of 322 becomes as fast as the SG-induced scatterings that exchange particles between 211 and 322, the attractor phase ends.
Equating $\Gamma_2$ with $\Gamma_HN_1^2$ shows that, if this happens long after $\tau$, it occurs at the time
\begin{equation}
t_{\rm end}
 \simeq\frac{2\Gamma_\infty}{3\Gamma_H\Gamma_2}.
\label{dh:eq:tend}
\end{equation}
In the top panel of Fig.~\ref{dh:fig:emission} we show the evolution of the two-level system, from the period of initial growth, followed by the attractor regime where both levels coexist, and ending at $\sim10^6\,$yr with the 322 level taking over. The same panel shows the later growth of the $n44$ levels, and the panels below show the GW emission (Sec.~\ref{dh:sec:radiation}). These curves come from our full evolution (App.~\ref{dh:app:ladder}), which reduces to \eqref{dh:eq:ode} at early times when the higher levels have not yet populated.

\section{Transition radiation}
\label{dh:sec:radiation}

Let us now turn to the GW radiation emitted in transition lines. We first discuss the frequency and radiated power of the $322\to211$ line, and then the radiation from the late-time cascade to higher levels. We then compare these lines with the annihilation signal targeted by earlier searches. 

The formulas in this section and the previous one are leading order in $\alpha$ and serve to explain the physics. To compute the stochastic GW signal, we instead evolve the occupation numbers numerically. We discuss relativistic corrections in the penultimate subsection.

\subsection{$322\to 211$ transition line}
The coexisting 322 and 211 levels radiate at the frequency given by the difference between their binding energies in \eqref{dh:eq:levels}.
At leading order in $\alpha$, this is 
\begin{equation}
f^{322\to211}_{\tr}\simeq0.75\,\mathrm{Hz}\left(\frac{M}{10M_\odot}\right)^{2}\left(\frac{\mu}{2\times10^{-12}\,\mathrm{eV}}\right)^{3}\,,
\end{equation}
so for stellar-mass BHs and the axion masses of interest the line lies in the deci-hertz band $\sim 0.1$ to $\sim 10\,$Hz.

The line frequency slowly drifts in time. As absorbed partners add mass to the BH during the attractor regime, the frequency increases. The cloud's own gravity also shifts the energy of each level $i$ by~\cite{bgls} 
\begin{equation}
\delta\omega_i=-\mu\alpha^2\sum_j\Lambda_{ij}q_j,
\end{equation}
where $q_j=\mu N_j/M$ is the mass in cloud level $j$, in units of the BH mass, and $\Lambda_{ij}$ follows from the cloud's Newtonian potential, including the recoil of the BH.
As the cloud empties, this shift shrinks and the frequency falls.\footnote{Together, the two effects give
\begin{equation}
\frac{\dot f^{322\to211}_{\tr}}{f^{322\to211}_{\tr}}\simeq2\frac{\dot M}{M}
 +\frac{1.51\dot q_{211}-0.14\dot q_{322}+\cdots}
 {1+1.51q_{211}-0.14q_{322}+\cdots},
\label{dh:eq:drift}
\end{equation}
with $\Lambda_{ij}$ from Ref.~\cite{bgls} and omitting the terms of other occupied levels.}
We follow each line frequency along the evolution of its cloud when computing the GW background (Sec.~\ref{dh:sec:sgwb}), though these drifts barely change the spectrum.

The two coexisting levels produce a mass density and a mass current that oscillate at their energy difference. Because the levels differ by $\Delta\ell=1$, the oscillating density has no quadrupole moment, only a dipole, which does not radiate, and an octupole. The GWs thus come from the mass octupole and the current quadrupole.
The power radiated in the $322\to211$ transition is~\cite{arvanitaki_dubovsky,bgls}
\begin{equation}
P^{322\to211}_{\tr}=C\,G\mu^4\alpha^{10}N_1N_2,
\label{dh:eq:power}
\end{equation}
where, to leading order in $\alpha$, the dimensionless coefficient is $C=3.637\times10^{-7}$.
During the attractor regime, at leading order in $\alpha$ the line luminosity is
\begin{equation}
P^{322\to211}_{\tr}=\frac{C\,G\mu^4\alpha^{10}}{3\Gamma_H(t+\tau)}.
\label{dh:eq:attractorpower}
\end{equation}

\subsection{Late-time cascade to higher levels and $n44\to322$ lines}
\label{dh:sec:ladder}

During the attractor regime, the scattering $322+322\to211+\infty$ keeps the 322 occupation small. Once the 211 cloud depletes, 322 can extract more BH spin and feed levels with $n\geq5$ and $\ell=m=4$ via
\begin{equation}
322+322\to n44+\mathrm{BH}.
\label{dh:eq:n44feed}
\end{equation}
The rate of this scattering is $\Gamma_{H,n}N_2^2(N_{n44}+1)$, with
\begin{equation}
\Gamma_{H,n}=2|\widetilde g_n|^2\,\widetilde r_+G^2\mu^5\alpha^3\,,
\label{dh:eq:n44rate}
\end{equation}
analogous to \eqref{dh:eq:scattering}, where $g_n$ is the dimensionless Newtonian amplitude for the partner to fall into the horizon (with the BH recoil subtracted). The tilde denotes that we regularize the contributions of nearby bound levels to this amplitude as in Ref.~\cite{fr} (see App.~\ref{dh:app:ladder}). 

We show the resulting growth of the $n44$ levels in the top panel of Fig.~\ref{dh:fig:emission}, where we compute the evolution of the system including $n44$ levels for all $n\le20$. Since the 322 spin-down threshold $\chi_2$ is lower than the 211 threshold $\chi_1$, this later family can also form around BHs whose birth spins were too small for a substantial 211 cloud. Crucially, that these levels coexist while 322 is still populated is entirely due to gravitational self-interactions. Without SG, the $n44$ levels would grow only by their own SR, which is too slow within the age of the Universe for $\alpha\lesssim0.4$, and at larger $\alpha$ only while 322 is empty.

The $n44$ levels filled by \eqref{dh:eq:n44feed} give rise to a ladder of $n44\to322$ transition lines (see Fig.~\ref{dh:fig:hero}), whose power we show in the middle panel of Fig.~\ref{dh:fig:emission}. 
At leading order in $\alpha$, the line frequencies are
\begin{align}
f^{n44\to322}_{\tr}\simeq{}&10.8\,\mathrm{Hz}\left(\frac1{18}-\frac1{2n^2}\right)\nonumber\\
&\times\left(\frac{M}{10M_\odot}\right)^{2}\left(\frac{\mu}{2\times10^{-12}\,\mathrm{eV}}\right)^{3}.
\end{align}
Unlike 322 and 211, the $n44$ and 322 levels differ by $\Delta\ell=2$ and have the same parity, so $n44\to322$ is a mass-quadrupole transition, the most efficient way to emit GWs. The power radiated in each $n44\to322$ transition is~\cite{arvanitaki_dubovsky,bgls}
\begin{equation}
P^{n44\to322}_{\tr}=C_nG\mu^4\alpha^8N_2N_{n44}\,,
\label{dh:eq:ladderpower}
\end{equation}
where $C_n$ is a dimensionless coefficient (see App.~\ref{dh:app:ladder} for details), without the $\alpha^2$ suppression in \eqref{dh:eq:power}.

Similarly to the attractor solution discussed previously, each $n44$ level is fed through \eqref{dh:eq:n44feed}, with rate $\propto N_2^2N_{n44}$. Unlike in the attractor solution, where the $322\to211$ transition is too slow to matter, the $n44\to322$ transition is fast, so radiative loss to 322 proceeds at the same time, with rate $\propto N_2N_{n44}$ from \eqref{dh:eq:ladderpower}. The two competing effects therefore balance at a fixed 322 occupation number, independent of $N_{n44}$. Equating the rate $\Gamma_{H,n}N_2^2N_{n44}$ at which the level is filled with the transfer rate $P^{n44\to322}_{\tr}/(\mu\alpha^2k_n)$ gives
\begin{equation}
\frac{N_2}{GM^2}
 =\frac{C_n/k_n}{2\,|\widetilde g_n|^2}
 \frac{\alpha}{\widetilde r_+},
\label{dh:eq:ladderbalance}
\end{equation}
where $k_n=(\omega_{n44}-\omega_{322})/(\mu\alpha^2)$ is the dimensionless frequency of the $n44\to322$ transition.

To conclude the discussion of cloud evolution, let us ask whether other levels are important to include. Note that two 322 particles carry total azimuthal number $m=4$. When the partner falls into the BH, it does so most efficiently as an $s$ wave, which carries no angular momentum, so the remaining particle must land in a level with $m=4$. Since $\ell\le2+2$, this selects $\ell=4$, i.e., the $n44$ levels. Other final levels need either a partner with angular momentum, which is suppressed at small $\alpha$, or a second macroscopic level such as 433, which forms only late and at larger couplings.

In our computation of the stochastic GW signal, we nevertheless evolve some of these levels too. Besides 322 and the $n44$ levels up to $n=20$, we include 433, 655, 766 and the $n88$ levels, which are filled by $n44+n'44\to n88+{\rm BH}$. In App.~\ref{dh:app:ladderode} we show that the levels we omit leave the SNR unaffected to within tens of percent.
We count each cloud's emission only until the 433 level becomes macroscopic. Specifically, once the 433 occupation number exceeds $10^{-6}GM_0^2$, we stop the cloud evolution, because 433 opens many more channels whose rates we cannot yet compute reliably. Note that for the stochastic background, stopping there is conservative, as emission after 433 grows can only add power.
In App.~\ref{dh:app:ladder} we list the levels we evolve and give the full set of rate equations.

\subsection{Transition lines versus annihilation}\label{dh:sec:annihilation}
Besides transitions, each level also radiates by annihilation, in which two scalars in the same level annihilate into a single graviton at twice the level frequency. Each level therefore emits a nearly monochromatic GW line for as long as it is populated. Most earlier GW searches for these clouds targeted this signal~\cite{tsukada,sun_cw,palomba,lvk_cw}.

However, as Refs.~\cite{fr,bgsw} recently pointed out, SG removes most of this annihilation signal. Once 322 grows, SG scattering drains the 211 cloud much faster than annihilation does. For example, for a $10M_\odot$ BH at $\alpha=0.1$, the 211 cloud lives $\sim0.3\,$yr instead of $\sim4\times10^5\,$yr~\cite{fr}, and only $\sim10^{-5}$ of its energy goes into annihilation GWs. Each line keeps its peak strain amplitude but is far shorter-lived, so far fewer emit at any given time. Without SG, forecasts predicted up to $\sim10^4$ Galactic 211 lines for Advanced LIGO~\cite{fr,abh} and a detectable background for LIGO O5~\cite{ellis}. With SG, fewer than one line remains at any mass~\cite{fr}.\footnote{Next-generation ground detectors could still detect some Galactic 211 annihilation lines despite SG~\cite{fr,zyg}, mainly at the lower end of the mass range we consider~\cite{benabou_inprep}.}\textsuperscript{,}\footnote{During the preparation of this manuscript, Ref.~\cite{zyg} appeared, which forecasts Galactic SG-driven transition lines from a single BH mass and spin.
It does not compute the stochastic background.} For the same reason, the published exclusions from LIGO data~\cite{tsukada,sun_cw,palomba,lvk_cw} were derived assuming long-lived clouds and likely no longer hold once SG is included.

Moreover, without SG, transition lines were shown to be weaker than annihilation. Levels with the same $\ell$ but different $n$ can grow simultaneously through SR, but give a significant signal only for $\ell\ge4$, which requires $\alpha\sim1$~\cite{abh}. The $322\to211$ line instead requires 211 and 322 to coexist, which needs a quartic self-interaction much stronger than that of the QCD axion~\cite{bgls}. SG changes this picture: it makes 211 and 322 coexist even for the QCD axion and later fills the $n44$ levels.
To see why the $n44\to 322$ transition lines remain detectable while the annihilation signal does not, we now compare, for a single cloud, the frequency and radiated energy of each signal.
Annihilation radiates at
\begin{equation}
f_{\rm ann}\simeq\frac{\mu}{\pi\hbar}\simeq4.8\,{\rm kHz}\left(\frac{\mu}{10^{-11}\,{\rm eV}}\right)\,,
\label{dh:eq:fann}
\end{equation}
a factor $\sim10^2$--$10^4$ above the transition-line frequencies.
The GW power of level $n\ell m$, with occupation $N_{n\ell m}$, is
\begin{equation}
P^{n\ell m}_{\ann}=c_{n\ell m}\,\alpha^{4\ell+10}\,\frac{\mu^2N_{n\ell m}^2}{GM^2},
\label{dh:eq:sideband}
\end{equation}
where $c_{n\ell m}$ is a dimensionless coefficient, with $c_{211}\simeq0.011$~\cite{superrad}. Note that annihilation removes scalars at the rate $\Gamma^{n\ell m}_{\ann}=P^{n\ell m}_{\ann}/(2\mu N_{n\ell m}^2)$, which is a negligible effect on cloud evolution when SG is included.

Without SG, 211 grows until the BH spin has dropped to the threshold $\chi_1$ of \eqref{dh:eq:thresholds}. A level with azimuthal number $m$ carries angular momentum $m/\mu$ per unit energy, so 211 reaches its maximum occupation $N_1^{\max}$ and stores the energy
\begin{equation}
E^{211}_{\ann}=\mu N_1^{\max}\simeq\alpha(\chi_0-\chi_1)M.
\label{dh:eq:e211}
\end{equation}
It then annihilates with the power $P^{211}_{\ann}$ of \eqref{dh:eq:sideband} over the time
\begin{equation}
T_{\ann}\simeq\frac{E^{211}_{\ann}}{P^{211}_{\ann}}=\frac{GM^2}{c_{211}\alpha^{14}\mu N_1^{\max}},
\label{dh:eq:tann}
\end{equation}
i.e., $\sim3\times10^5\,$yr at leading order in $\alpha$, close to the lifetime quoted above. Whenever $T_{\ann}$ is shorter than the age of the Universe, annihilation thus radiates essentially all of $E^{211}_{\ann}$.

We can compare the energy radiated by annihilation ignoring SG to that radiated by the $322 \to 211 $ transition with SG, $E^{322\to211}_{\tr}$, by integrating the power \eqref{dh:eq:attractorpower}
until the attractor regime ends at $t_{\rm end}$ (see \eqref{dh:eq:tend}). This gives
\begin{equation}
\frac{E^{322\to211}_{\tr}}{E^{211}_{\ann}}\simeq\frac{C\alpha^5\ln(t_{\rm end}/\tau)}{3c_H\widetilde r_+(\chi_0-\chi_1)}\,.
\label{dh:eq:etr}
\end{equation}
Here $c_H$ and $\tau$ are defined in \eqref{dh:eq:scattering} and below \eqref{dh:eq:tail}. For $\alpha=0.1$, $\ln(t_{\rm end}/\tau)\simeq20$ and this ratio is $\sim4\times10^{-10}$ at leading order. The line thus lasts until $t_{\rm end}$, but SG keeps the two occupations, and hence its power, small.

We now consider the $n44\to322$ line. After 211 has depleted, 322 grows until the spin has dropped to $\chi_2$, extracting energy $E_{322}\simeq(\alpha/2)(\chi_1-\chi_2)M$. Its particles scatter through $322+322\to n44+{\rm BH}$, so $\sim E_{322}/2\mu$ particles reach the $n44$ levels. A fraction $f_{\rm GW}$ of them return to 322 by emitting a graviton of energy $\Delta E_n=(\alpha^2\mu/2)(1/9-1/n^2)$ (from \eqref{dh:eq:levels}), while the rest escape through $n44+n'44\to322+\infty$. Since particles returned to 322 scatter again, each particle that 322 extracts eventually yields $2f_{\rm GW}/(3-f_{\rm GW})$ gravitons. Hence
\begin{equation}
\frac{E^{n44\to322}_{\tr}}{E^{211}_{\ann}}\simeq \frac{2f_{\rm GW}}{3-f_{\rm GW}}\,\frac{\alpha^2}{4}\left(\frac19-\frac1{n^2}\right)\frac{\chi_1-\chi_2}{\chi_0-\chi_1}\,.
\label{dh:eq:eladder}
\end{equation}
For $\chi_0=0.9$ and $\alpha_0=0.1$, numerically solving for the level occupations gives $f_{\rm GW}\simeq0.7$. Taking $n=5$, the above ratio is then $\sim4\times10^{-5}$, close to the numerical result.

Thus, for a given cloud, the transition lines emit $\gtrsim10^{-5}$ (for $\alpha_0\gtrsim0.1$) of the energy that 211 annihilation would have radiated without SG, almost all of it in the $n44\to322$ lines (bottom panel of Fig.~\ref{dh:fig:emission}). Fortunately, the transitions radiate at $\sim0.01$--$30\,$Hz, where the same strain sensitivity reaches $\Omega_{\rm GW}$ $\sim10^6$--$10^{12}$ times smaller than at the annihilation frequency of the same clouds. Indeed, as we show in the following section, integrating the transition radiation over the cosmological population of BH clouds, DECIGO and BBO would detect the resulting GW background over a wide range of axion masses, and Einstein Telescope and Cosmic Explorer at the higher masses.

\subsection{Relativistic corrections}\label{dh:sec:relcorr}

So far we have treated the cloud evolution nonrelativistically. Let us now consider relativistic corrections, which are controlled by the cloud's velocity, $v\sim\alpha/n$, and by its gravitational potential, $GM/r\sim\alpha^2/n^2$. They are therefore small for light axions, where the stochastic GW background comes from clouds with $\alpha\lesssim0.1$. At the high-mass end, $\mu\gtrsim6\times10^{-12}\,$eV, every cloud has $\alpha\gtrsim0.2$ such that relativistic effects become meaningful. 

Broadly, relativistic effects change three inputs to the cloud evolution. First, the SR rates change by factors of up to $\mathcal{O}(10)$ for $\alpha\le0.45$ relative to their leading-order values, \eqref{dh:eq:sr}. Second, the SG rates are modified (e.g., the absorption rate changes by factors of up to a few~\cite{bgsw}). The SR and SG rates directly affect the occupation numbers of the levels. Third, the GW power from transition lines changes by tens of percent. Along with the escape rates, it determines the fraction of the cloud's energy that is emitted in GWs (rather than in scalars).

In our numerical evolution, we take the SR rates of the various levels from exact solutions of the Klein--Gordon equation on the Kerr background~\cite{leaver,dolan,superrad}. We also compute the coefficients $C_n$ of the transition powers (cf.~\eqref{dh:eq:ladderpower}) from the Teukolsky equation on the Kerr background~\cite{omiya}, which includes the relativistic corrections to the GW emission to all orders in $\alpha$ (see App.~\ref{dh:app:ladder}). Relativistic corrections also shift the level frequencies of \eqref{dh:eq:levels} through spin-dependent terms at $\mathcal{O}(\alpha^5)$~\cite{spectra,Baumann:2018vus}, which move each line by a fraction $\lesssim\alpha^2$ of its frequency. For a broadband background this is negligible, and we include only the fine-structure term of \eqref{dh:eq:levels} in the line frequencies.\footnote{The cloud's own gravity also shifts the line frequencies~\cite{may_east,takahashi,cannizzaro_relpt} by a fraction of order its mass relative to the BH's, which is equally negligible here, though we include it at leading order.}

The SG rates, however, we compute only at leading order in $\alpha$. Relativistic corrections enter them in several ways. The SG interaction itself receives post-Newtonian corrections to the amplitudes of up to $\sim10\%$ at $\alpha\simeq0.2$ (at $\mathcal{O}(\alpha^2)$)~\cite{bgsw}. Larger corrections come from the wavefunctions: the absorbed partner, mostly an $\ell=0$ wave, reaches the horizon, where its relativistic wavefunction is larger than the hydrogenic one, which raises the absorption rates by factors of a few near $\alpha\simeq0.2$~\cite{bgsw,zyg}. 
In addition, some absorption channels lie near a resonance, which makes them sensitive to small relativistic shifts of the level energies. In these channels, the infalling partner has nearly the energy of another bound level. At leading order the rate would diverge where the two energies coincide, so, following Ref.~\cite{fr}, we regularize each such contribution with a Breit--Wigner form~\cite{breit_wigner} whose width is the rate at which the BH absorbs the nearby level (see App.~\ref{dh:app:ladder}).\footnote{At $\alpha\gtrsim0.2$ this regularization changes the SG absorption rates by factors of order unity, which signals that a relativistic treatment is needed~\cite{fr}. In particular, we find that it enhances $211+211\to322+{\rm BH}$ by factors up to $\sim9$, peaking at $\alpha\simeq0.34$, where the energy of the absorbed partner approaches that of the 200 level.
It also slows the population of the $n44$ levels, which leaves more particles in 322, so that 433 grows much earlier at $\alpha\gtrsim0.15$ than with unregularized rates.}
To avoid large relativistic corrections to the SG rates, we impose a cut and include only clouds born at $\alpha_0\le0.45$.

Let us now estimate how much relativistic corrections to the SG rates can change the stochastic GW signal. 
Although the occupation numbers of the various levels are sensitive to these SG rates, the total energy radiated in the $n44\to322$ lines is much less so as it is constrained by angular-momentum conservation. Indeed, if the spin-down completes before 433 grows and within the age of
the Universe, then as in \eqref{dh:eq:eladder} we have
\begin{equation}
E^{n44\to322}_{\tr}\simeq\frac{2f_{\rm GW}}{3-f_{\rm GW}}\,\frac{\alpha^3}{4}\left(\frac19-\frac1{n^2}\right)(\chi_1-\chi_2)M\,,
\label{dh:eq:ladbudget}
\end{equation}
where $\chi_1$ is replaced by the natal spin $\chi_0$ if no 211 cloud forms. Ignoring the weak dependence on $n$, the radiated energy therefore depends on the SG rates only through $f_{\rm GW}$.
We can estimate $f_{\rm GW}$ analytically when one $n44$ level carries the emission and the occupations change only slowly. In this case $N_2$ is fixed as in \eqref{dh:eq:ladderbalance}, but larger by a factor $1/f_{\rm GW}$ because of escape. $N_{n44}$ follows from the balance of 322, which SR refills at the rate $\Gamma_2N_2$. Particles leave the $n44$ level in two ways: (i) through GW emission, at the rate $\gamma_nN_2N_{n44}$ with $\gamma_n=C_nG\mu^3\alpha^6/k_n$, and (ii) through the escape channel $n44+n44\to322+\infty$, which removes two of them per event, at the rate $\Gamma_{\infty,n}N_2N_{n44}^2$, where $\Gamma_{\infty,n}$ is the escape coefficient of this channel.\footnote{The balance of the $n44$ level, $\Gamma_{H,n}N_2^2N_{n44}=\gamma_nN_2N_{n44}+2\Gamma_{\infty,n}N_2N_{n44}^2$, gives $\Gamma_{H,n}N_2=\gamma_n/f_{\rm GW}$ with $f_{\rm GW}=\gamma_n/(\gamma_n+2\Gamma_{\infty,n}N_{n44})$. The balance of 322, $\Gamma_2N_2+\gamma_nN_2N_{n44}+\Gamma_{\infty,n}N_2N_{n44}^2=2\Gamma_{H,n}N_2^2N_{n44}$, then gives $\Gamma_2=\gamma_nN_{n44}+3\Gamma_{\infty,n}N_{n44}^2$.} This gives
\begin{equation}
f_{\rm GW}\simeq\frac{3}{2+\sqrt{1+12\Gamma_{\infty,n}\Gamma_2/\gamma_n^2}}\,,
\label{dh:eq:fgw}
\end{equation}
which is independent of the SG absorption rate for $322+322\to n44+{\rm BH}$, and depends only weakly on the SG escape rate. In our calculation $f_{\rm GW}\sim0.3$--$0.9$, typically $\sim0.5$, and \eqref{dh:eq:fgw} agrees with the numerical evolution to within $\sim20$--$40\%$ for $\alpha\lesssim0.3$, and to within a factor $\sim2$ for $\alpha\lesssim0.45$. Therefore, we expect that the amplitude of the GW background changes by at most factors of order unity even if the SG rates change by an order of magnitude. Since the peak of the spectrum lies in the DECIGO and BBO bands, we only expect $\mathcal{O}(1)$ effects on their SNR. The Einstein Telescope and Cosmic Explorer SNRs depend instead on the high-frequency tail from clouds born near our cut, and are more sensitive.

The above argument relies on the spin-down completing within the age of the Universe and before the 433 level grows. Both conditions hold in our leading-order calculation.\footnote{Except for the lightest axions, $\mu\lesssim3\times10^{-13}\,$eV.
There the spin-down is still under way today, and the energy radiated so far is below \eqref{dh:eq:ladbudget}. This is harmless for the present discussion of the high-mass region $\mu\gtrsim6\times10^{-12}\,$eV.} 
If 433 instead grew before the spin-down completed, the emission would be cut short. Since 433 grows through the gravitational scattering $322+322\to433+{\rm BH}$ as well as through SR, when it becomes macroscopic is also affected by relativistic corrections to the SG absorption rate. 
Therefore, as a test of the above argument, we multiply a given family of SG rates ($322+322\to n44+{\rm BH}$ for all $n$, all escape channels $i+j\to k+\infty$, and $322+322\to433+{\rm BH}$), or all SG rates together, by constant factors between $0.1$ and $100$. This range is wider than plausible relativistic corrections to these rates.\footnote{Of course, in detail the corrections depend on the channel and on $\alpha$, and are enhanced near resonances, as discussed above. We only seek to bracket their amplitude.}   
Even so, factors between $0.1$ and $100$ change the peak of $h^2\Omega_{\rm GW}$ by at most a factor of $\sim 4$, mostly through the escape rates, broadly consistent with \eqref{dh:eq:fgw}. The detectable axion mass ranges move much less, by at most $\sim20\%$, as expected since the SNR falls steeply with mass near the edges of the ranges. We show this in Fig.~\ref{dh:fig:ratevariants}.

The ranges are less robust when two families change in opposite directions. Lowering the rates of $322+322\to n44+{\rm BH}$ leaves more particles in 322, and raising that of $322+322\to433+{\rm BH}$ then lets 433 grow before the clouds born at the largest $\alpha_0$ have radiated. If these rates are multiplied by $0.1$ and $10$, respectively, the upper ends of the DECIGO and BBO mass ranges fall by only $\sim10\%$. In the most extreme case, factors of $0.1$ and $100$ with the escape rates also multiplied by $100$, clouds born at $\alpha_0\gtrsim0.23$ no longer radiate before 433 grows. DECIGO (BBO) then reaches $\mu\simeq6.1\times10^{-12}$ ($6.6\times10^{-12}\,$eV), instead of $\sim 1.2\times10^{-11}\,$eV, and Einstein Telescope and Cosmic Explorer no longer detect the background.

A self-consistent calculation of the SG rates at large $\alpha$ must treat both the cloud and its gravitational field relativistically~\cite{bgsw}. The levels are then bound states of the Kerr BH instead of the hydrogenic states of a Newtonian $1/r$ potential. Their mutual gravity follows from the Einstein equations linearized about the Kerr metric, and the absorption and escape rates should then be computed from the flux of the scattered wave into the horizon and out to infinity. In Ref.~\cite{benabou_inprep}, the author computes relativistic corrections to the SG rates along these lines and studies their effect on the GW signal.

Preliminary results indicate
that, for the emission before 433 becomes macroscopic, which is all we include here, the total energy of the GW background agrees with the calculation in this work to within $\sim20\%$ for $\mu\lesssim10^{-11}\,$eV. Further, the 
detectable mass ranges agree to within $10\%$ with our fiducial calculation here for the various GW observatories. Interestingly,
the fully relativistic computation suggests that our cut $\alpha_0\le0.45$ is close to what happens physically: there, $322+322\to433+{\rm BH}$ makes 433 grow much faster than in our leading-order calculation for $\alpha_0\gtrsim0.3$, but still after spin-down completes. For clouds born above $\alpha_0\simeq0.4$--$0.48$, depending on the natal spin, 433 then becomes macroscopic before the transitions we include here have radiated. With relativistic corrections to the SG rates accounted for, the clouds that our cut $\alpha_0\le0.45$ excludes thus contribute little.

\subsection{Quartic self-interactions}\label{dh:sec:quartic}

Thus far we have neglected the axion's nongravitational self-interaction. Here we show that for the QCD axion at the masses we consider, it changes the detectable mass range negligibly, so we can safely omit it.

The axion potential contains an attractive quartic term, $V(\phi)\supset-\lambda\phi^4/4!$ with $\lambda=c\,\mu^2/f_a^2$, where $c\simeq0.35$ for the QCD axion~\cite{GrillidiCortona:2015jxo,qcd_mass}.
In every scattering channel this term adds a contact contribution to the gravitational amplitude. For $211+211\to322+{\rm BH}$ the contributions cancel at $f_a=\sqrt c\,f_{\rm eq}$~\cite{fr}, with (at small $\alpha$)
\begin{equation}
f_{\rm eq}\simeq0.25\,\alpha M_{\rm Pl}\simeq6\times10^{16}\,{\rm GeV}\left(\frac{\alpha}{0.1}\right),
\label{dh:eq:fcross}
\end{equation}
and gravity dominates for $f_a\gg \sqrt c\,f_{\rm eq}$~\cite{fr,bgsw}. If the quartic instead dominates, it spreads the cloud over many high-$n$ levels or drains it into the ground state and empties 211 before it saturates~\mbox{\cite{csw,bottaro}}. The cloud then stays small, and our calculation no longer applies. For our calculation to be valid, two further conditions must hold: the cloud must stay below the largest mass that quartic scattering allows~\cite{bottaro}, and far from the ``bosenova,'' i.e., the collapse that occurs once the attractive quartic self-interaction overcomes the cloud's pressure~\cite{arvanitaki_dubovsky,yoshino_kodama_bosenova}.

For the QCD axion, $f_a\gtrsim5\times10^{17}\,$GeV $\gtrsim3\sqrt c\,f_{\rm eq}$ in our mass range (for $\alpha_0\le0.45$). Gravity therefore dominates. In the scattering channels of our network, we find that the quartic's contact term is at most $\sim10\%$ of the gravitational amplitude, except in channels that pair 211 with higher levels, which matter little because 211 has largely depleted by the time those levels fill. Adding this contact term to every channel moves the upper edge of the detectable mass range by $\lesssim1\%$ (see App.~\ref{dh:app:ladder}). Processes that only the quartic can drive, such as the number-changing $211+211+211\to\infty$~\cite{bgls}, are negligible across a much wider range of decay constants~\cite{csw}.
Also, for the $f_a$ above, the quartic mass bound exceeds the BH mass, and SR fills each level far below the occupation at which it would collapse~\cite{arvanitaki_dubovsky,yoshino_kodama_bosenova,abh}. 

Unlike for the QCD axion, the decay constant of a generic axion-like particle (ALP) is not tied to $\mu$, so our forecast applies to an ALP only for $f_a\gg \sqrt c\,f_{\rm eq}$. We leave to future work how small an $f_a$ the stochastic GW signal could probe.

\section{Stochastic GW background from extragalactic clouds}
\label{dh:sec:background}

We now turn to the GW signal from the transition lines of clouds around BHs formed across cosmic history.
 The cosmological BH population is large, and nearly all its lines are too faint to detect individually and each is redshifted differently, so the ensemble of 
 lines forms a stochastic background. As we show, DECIGO and BBO can detect this background by cross-correlating their detectors.
Below, we describe the cosmic BH population and compute the stochastic background, whose detection we discuss in Sec.~\ref{dh:sec:noise}.

\subsection{Cosmic cloud population}\label{dh:sec:population}

To calculate the stochastic background, we integrate over all BHs born across cosmic history the radiation each cloud emits as it ages. BHs form at the rate set by the star-formation history and the number of BHs of each birth mass per unit stellar mass formed. The emissivity per comoving volume and source frequency is
\begin{align}
\epsilon(t,f_s)&=\!\int\!\dd M_0\!\int_0^t\!\dd a\,\psi(t-a)\Phi(M_0,z_b)\!
 \left\langle\frac{\dd P}{\dd f_s}\right\rangle(M_0,a).
\label{dh:eq:emissivity}
\end{align}
Here $M_0$ is the BH birth mass, $a$ its age, $z_b$ its birth redshift, $\psi(t)$ is the star-formation rate per unit comoving volume, and $\Phi(M_0,z_b)\dd M_0$ the number of BH births per unit stellar mass formed. $\dd P/\dd f_s$ is the GW power that one cloud radiates per unit frequency $f_s$ in the BH frame, and $\langle\cdots\rangle$ denotes its average over the natal-spin distribution $p_\chi$ from which each BH draws its spin independently. Given that BH natal spins are poorly known, we fiducially model $p_\chi$ as uniform, $U(0,1)$, and independent of redshift. We later discuss systematic variations of the spin distribution.

We obtain $\dd P/\dd f_s$ by summing over the lines of each evolved cloud. Each line is nearly monochromatic at fixed BH age~$a$, so \begin{equation}
\dd P/\dd f_s=\sum_\ell P_\ell(a)\,\delta[f_s-f_\ell(a)]\,,
\end{equation}
where $P_\ell(a)$ and $f_\ell(a)$ are the instantaneous power and frequency of line $\ell$.
The continuum arises because line frequencies change as the BH and cloud evolve (cf.~\eqref{dh:eq:drift}), and because the energy-density spectrum is integrated over birth masses, ages, spins and redshift. In practice we histogram the emitted energy in source frequency and age.
We find that the $322\to211$ and $n44\to322$ families carry essentially all the transition power of the levels we evolve (in particular, prior to the 433 occupation becoming macroscopic). Other transitions among these levels, such as the octupole $n44\to211$, are $\gtrsim10^2$ times weaker and we neglect them.

We adopt the cosmic star-formation rate density $\psi$ of Ref.~\cite{madau_dickinson}, which assumes a Salpeter initial mass function for stars of $0.1$--$100M_\odot$~\cite{salpeter}.
We construct $\Phi$ in three steps. First, stars are drawn from this initial mass function. Second, each star's initial mass is mapped to a remnant mass with the delayed supernova model of Ref.~\cite{fryer12}, in which the explosion is launched relatively late after core collapse, so that remnant masses vary continuously with stellar mass, without a gap between neutron stars and BHs. We use the fitting formulas of Ref.~\cite{smb15}, which give the remnant mass as a function of the star's initial mass and its metallicity $Z$, the mass fraction of elements heavier than helium. Note that these fits describe single stars. In a binary, mass transfer can strip a star's envelope before collapse, lowering its remnant mass~\cite{schneider21} and thus changing the background. We do not model this effect. 

Third, we include the pair instability in massive stars. Electron--positron pair production in their cores reduces pressure support and can trigger pulses of explosive mass loss.
Stars that lose mass in a series of such pulses leave BHs of $\sim35$--$60M_\odot$, depending on metallicity, and somewhat heavier stars are disrupted entirely~\cite{sm17}, so we choose to cap remnant masses at $45M_\odot$. Heavier BHs can still form through mergers of BHs or of stars in dense clusters, or from stars massive enough to collapse directly above the gap. Such BHs, including intermediate-mass BHs of $\sim10^2$--$10^3M_\odot$, reach the relevant couplings at lower axion masses, where at couplings $\alpha\gtrsim0.2$--$0.3$ their lines still fall in the DECIGO and BBO band. Given that their abundance and spins are quite uncertain, we conservatively do not include them in our fiducial BH population model. We verify, however, that raising the cutoff to $100M_\odot$ lowers our projected mass reach to $1.4\times10^{-13}\,$eV. 

Because remnant masses depend on $Z$, we average over a lognormal metallicity distribution, with standard deviation 0.5 in $\log_{10}Z$, about the mean history $Z(z)$ of Ref.~\cite{madau_fragos}. We fiducially take the minimum BH mass to be $5M_\odot$. We later discuss the dependence of the stochastic signal on this choice, which, together with the natal-spin distribution, dominates the uncertainty in the upper edge of our projected mass range. At solar metallicity and the Milky Way star-formation rate, this gives $\sim0.5$ BH births per century.
We include births to $z=15$ and assume a Planck 2018 cosmology~\cite{planck18} ($H_0=67.7\,\mathrm{km\,s^{-1}\,Mpc^{-1}}$ and $\Omega_m=0.31$).
We show the resulting birth-mass distribution and the cosmic birth-rate density of BHs above $30M_\odot$, which dominate the signal at the low-mass end of our reach, in Fig.~\ref{dh:fig:popinputs}. We summarize our fiducial choices in Table~\ref{dh:tab:population}.

\begin{table}[t]
\centering\setlength{\tabcolsep}{4pt}
\caption{Our fiducial BH population model used in the calculation of the extragalactic GW background. We consider systematic variations in Sec.~\ref{dh:sec:reach}.}
\label{dh:tab:population}
\begin{tabular}{@{}ll@{}}\hline\hline
Ingredient & Fiducial \\\hline
\parbox[t]{0.42\columnwidth}{\raggedright Star-formation history\strut} & \parbox[t]{0.54\columnwidth}{\raggedright Ref.~\cite{madau_dickinson}\strut} \\
\parbox[t]{0.42\columnwidth}{\raggedright Initial mass function\strut} & \parbox[t]{0.54\columnwidth}{\raggedright Salpeter, $0.1$--$100M_\odot$~\cite{salpeter}\strut} \\
\parbox[t]{0.42\columnwidth}{\raggedright Remnant masses\strut} & \parbox[t]{0.54\columnwidth}{\raggedright Delayed supernova model~\cite{fryer12}, fits of Ref.~\cite{smb15}\strut} \\
\parbox[t]{0.42\columnwidth}{\raggedright Pair-instability cutoff\strut} & \parbox[t]{0.54\columnwidth}{\raggedright $45M_\odot$~\cite{sm17}\strut} \\
\parbox[t]{0.42\columnwidth}{\raggedright Metallicity\strut} & \parbox[t]{0.54\columnwidth}{\raggedright Lognormal, width $0.5$ in $\log_{10}Z$, about the mean $Z(z)$ of Ref.~\cite{madau_fragos}\strut} \\
\parbox[t]{0.42\columnwidth}{\raggedright Minimum BH mass\strut} & \parbox[t]{0.54\columnwidth}{\raggedright $5M_\odot$\strut} \\
\parbox[t]{0.42\columnwidth}{\raggedright Natal spins\strut} & \parbox[t]{0.54\columnwidth}{\raggedright Uniform, $U(0,1)$\strut} \\
\parbox[t]{0.42\columnwidth}{\raggedright Birth redshifts\strut} & \parbox[t]{0.54\columnwidth}{\raggedright $z\le15$, flat $\Lambda$CDM~\cite{planck18}\strut} \\
\parbox[t]{0.42\columnwidth}{\raggedright Birth couplings\strut} & \parbox[t]{0.54\columnwidth}{\raggedright $\alpha_0\le0.45$\strut} \\\hline\hline
\end{tabular}
\end{table}

Note that above we implicitly assume that each BH hosts a cloud from birth to today which is unperturbed by, e.g., a companion star or BH, a merger, or accretion. In reality, many of the BHs across cosmic history have a companion. A companion of mass $M_b$ at separation $a_b$ exerts a tidal acceleration across a cloud of radius $r_c$ that is $\sim(M_b/M)(r_c/a_b)^3$ times the BH's own gravitational acceleration at $r_c$~\cite{Baumann:2018vus}. The cloud is thus strongly distorted only if the companion lies within a few cloud radii. Cloud radii grow as $r_c\sim n^2r_B$, with Bohr radius $r_B=GM/(c^2\alpha^2)$~\cite{spectra}, so the higher levels are the most fragile. Even so, in the most extreme case that contributes to our background, for $M=45M_\odot$ and $\alpha=0.08$ the $n=20$ level extends only to $\sim0.03\,$AU, so only close binaries distort it directly.

A companion can also move scalars into levels that the BH absorbs, through orbital resonances, or strip the cloud by ionizing it~\cite{binary_cloud,binary_resonances,binary_ionization,Tomaselli:2024dbw}.\footnote{A cloud around a BH in a binary can also change the orbit, and hence the inspiral and merger waveform~\cite{binary_selfgravity,scalar_cloud_bbh_nr,scalar_env_lvk}. We do not consider this separate GW signature.} 
This transfer does not require a resonance. In an inspiraling binary, the companion's tide mixes the 322 level with the $s$-wave level 300 over a wide range of orbital frequencies~\cite{Tomaselli:2026dep,bgsw}. This drains 322, which sources our lines, and can halt the depletion of 211 from SG~\cite{bgsw}.\footnote{At larger couplings it is also expected to cut off the cascade to high $n$~\cite{bgsw}.} If the companion eventually merges with the BH, the cloud's evolution ends, although the remnant, heavier and born spinning, can grow a new cloud, as discussed above for heavier BHs. Mass transfer from a companion can likewise spin the BH up and reenable SR~\cite{Fragos:2014cva,Hui:2022sri}.

We do not model these effects. Disrupted clouds lower the stochastic signal, while clouds regrown after a merger or a spin-up add to it, so neglecting the latter is conservative. If companions and mergers removed the same fraction of clouds at every BH mass, spin and age, they would only rescale the background, like a smaller fraction of BHs born spinning, which we vary in Sec.~\ref{dh:sec:reach}. (In reality this fraction varies, so they can also change the shape of the background.) As Fig.~\ref{dh:fig:reachvariants} shows, even if only $3\%$ of BHs hosted unperturbed clouds, the QCD axion mass range detectable by DECIGO would shrink only to $2.3\times10^{-13}$--$9.7\times10^{-12}\,$eV.

The dependence of cloud disruption on BH age affects the two edges of this mass range differently. Near the upper edge the emission is completed within $\sim2\,$yr of BH formation, so later mergers and slow orbital evolution are unimportant. A companion already present at birth could still affect these clouds, though. Near the lower edge the emitting clouds are older than $10\,$Gyr. We compute that if clouds were disrupted after $100\,$Myr, the lower edge would be $3\times10^{-13}\,$eV. Accounting for mergers and companions properly would require evolving the cloud together with the orbit, which we leave to future work.

Accretion from the ambient interstellar medium, by contrast, is negligible for isolated stellar BHs. Even at the Bondi accretion rate~\cite{bondi52}, a BH moving at speed $v$ through gas of density $n$ gains a fraction $\Delta M/M\sim10^{-4}\,(M/10M_\odot)(n/1\,{\rm cm}^{-3})(v/20\,{\rm km\,s^{-1}})^{-3}$ of its mass over the age of the Universe. Averaging this rate over the phases of the interstellar medium and the BH velocity distribution of Ref.~\cite{agol_kamionkowski}, we find $\Delta M/M\lesssim
2\times10^{-3}$ for the heaviest BHs in our population. If accreted gas carries at most the angular momentum of the innermost stable orbit, the spin changes by $\Delta\chi\lesssim3.7\,\Delta M/M$, which is therefore negligible. 

\subsection{Stochastic GW background}\label{dh:sec:sgwb}

A transition line emitted at frequency $f_s$ by a cloud at redshift $z$ is observed today with frequency $f=f_s/(1+z)$ and the radiated energy is diluted by $1+z$. The energy-density spectrum is thus~\cite{phinney}
\begin{equation}
\Omega_{\rm GW}(f)=\frac{f}{\rho_c c^2}\int\dd z\,
 \frac{\epsilon(z,f(1+z))}{(1+z)H(z)},
\label{dh:eq:omega}
\end{equation}
where $\rho_c=3H_0^2/(8\pi G)$ and $H(z)$ is the Hubble rate. 
An isotropic, unpolarized background contributes the one-sided strain power spectral density (PSD)~\cite{allen_romano}
\begin{equation}
S_{\rm xg}(f)=\frac{3H_0^2}{2\pi^2f^3}\Omega_{\rm GW}(f)\,
\label{dh:eq:sxg}
\end{equation}
in sky-averaged units.
This cosmic average does not include the BHs of the Milky Way. Note, however, that the transition radiation emitted by clouds around Galactic BHs, given their proximity, may be resolvable as individual GW lines. 
We leave the signal from clouds around Galactic BHs to future work (though we comment on this later in Sec.~\ref{dh:sec:discussion}). 

\begin{figure*}[t]
\centering
\includegraphics[width=0.8\textwidth]{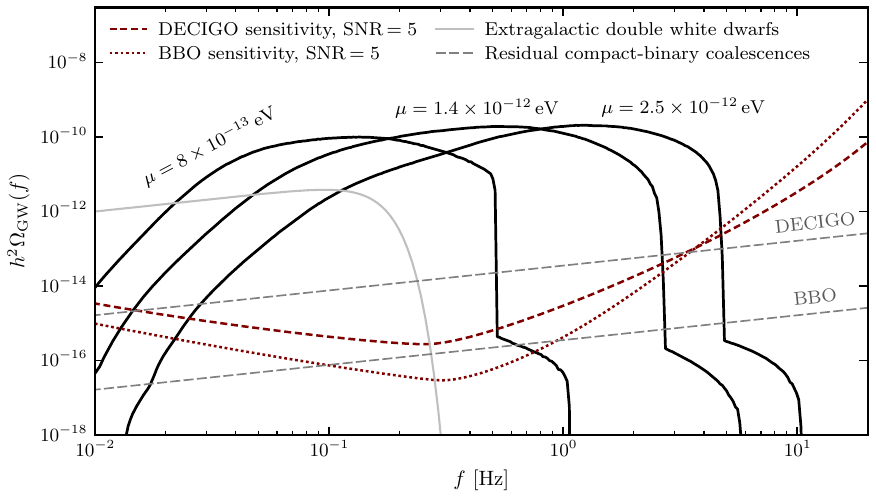}
\caption{The extragalactic transition background (solid) for three axion masses $\mu$ (annotated). We also show the DECIGO and BBO power-law-integrated sensitivity curves (maroon), constructed as in Ref.~\cite{thrane_romano} such that a power-law GW signal tangent to a curve would be detected with $\mathrm{SNR}=5$.\textsuperscript{\ref{dh:fn:pli}}
We assume an observing period of $T=4\,$yr. 
We additionally indicate the inspiral foregrounds of extragalactic double white dwarfs (solid light gray) and of unresolved compact binaries for 
DECIGO and BBO (dashed gray).}
\label{dh:fig:omega}
\end{figure*}

In Fig.~\ref{dh:fig:omega} we plot the background spectrum from \eqref{dh:eq:omega} for three QCD axion masses, $\mu=8\times10^{-13}$, $1.4\times10^{-12}$ and $2.5\times10^{-12}\,$eV. The background is almost entirely due to $n44\to322$ transitions, with $322\to211$ lines contributing $\lesssim10^{-5}$ of the frequency-integrated power for $\mu\gtrsim4\times10^{-13}\,$eV. 
The spectrum peaks near the redshifted $544\to322$ frequency of clouds with $\alpha_0\simeq0.2$--$0.4$. 
We also note that the spectra end in a sharp drop.
For the lowest mass, this feature is due to the pair-instability cutoff of our remnant model, which assigns every remnant that would exceed $45M_\odot$ exactly that mass. These BHs, the heaviest in the population, emit at the highest frequency, and the nearest ones ($z\simeq0$) set the frequency of this drop: the $544\to322$ line, at $\simeq0.5\,$Hz for $\mu=8\times10^{-13}$\,eV. For the two higher masses, where these BHs lie above our cut on $\alpha_0$, the drops
come instead from clouds born at the cut, $\alpha_0=0.45$. The weaker emission beyond each drop is the $322\to211$ line.

\begin{figure}[t]
\centering
\includegraphics[width=\columnwidth]{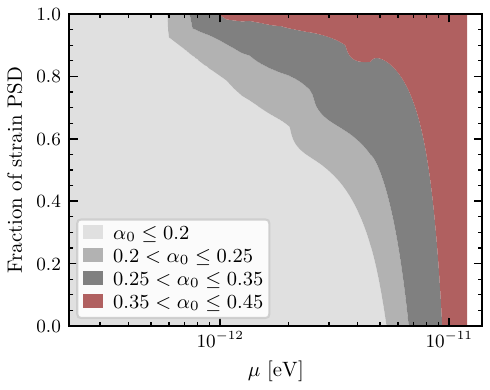}
\caption{Fraction of the extragalactic background strain PSD $S_{\rm xg}$, integrated over all frequencies, generated by clouds in each range of gravitational coupling at birth~$\alpha_0$.}
\label{dh:fig:origin}
\end{figure}

In Fig.~\ref{dh:fig:origin} we show the contribution of different birth couplings to the stochastic background PSD. Since our BHs are born with masses $5$--$45M_\odot$, all clouds have $\alpha_0\le0.2$ for $\mu<5.9\times10^{-13}\,$eV, and none do for $\mu>5.3\times10^{-12}\,$eV.
As we discuss, our cloud evolution is most reliable at these smaller $\alpha_0$ as relativistic corrections to the SG escape rates become more important at larger couplings. Since leaving out clouds can only lower the background, keeping only clouds born at $\alpha_0\le0.2$ is conservative. Even then, DECIGO and BBO would detect this background for QCD axion masses from $\mu\simeq2.3\times10^{-13}\,$eV up to $5.3\times10^{-12}\,$eV, the largest mass at which such clouds exist (see Fig.~\ref{dh:fig:bkgreach}).

Finally, we remark that \eqref{dh:eq:emissivity} treats the BHs as a continuous population and integrates the emission of a single cloud over the distribution of birth times, metallicities, masses and spins. In units of the birth mass, a cloud's evolution depends only on its birth coupling $\alpha_0$ and spin $\chi_0$, so one history serves every BH with the same $(\alpha_0,\chi_0)$, rescaled in time and frequency. We therefore tabulate these histories on a grid of $(\alpha_0,\chi_0)$, from which we interpolate, and bin the emission in frequency and age before redshifting it. A priori, the interpolation and binning could bias the result. Indeed, the GW emission switches on abruptly at certain thresholds in spin and coupling, e.g., where the $n44$ levels begin to populate, and interpolation can misplace such features. To validate the procedure, we follow Ref.~\cite{ellis} and also simulate the BH population directly via Monte Carlo. We draw individual BHs at random from the same distribution, evolve each cloud from its own birth parameters, and redshift each BH's emission from its own birth time. There are far too many BHs in the Universe to follow every one, so we simulate a random sample of $\gtrsim500$ BHs and weight each BH by the number of real BHs it represents. We perform this test at each of nine axion masses across our detectable mass range and find that in all cases the two methods agree in energy density to within $\sim 10\%$.

\section{Detecting the stochastic background with DECIGO and BBO}
\label{dh:sec:noise}

Our goal now is to forecast the detectability of the extragalactic signal with DECIGO and BBO. 

\subsection{Noise sources}\label{dh:sec:noisesources}

Let us first discuss astrophysical foregrounds at deci-hertz frequencies, and then turn to instrumental noise (see Ref.~\cite{Sedda:2019uro} for an overview of sources in the deci-hertz band, and Ref.~\cite{kawamura_decigo} for the DECIGO design). 

Two astrophysical foregrounds compete with the cloud background in this band. One comes from the GW radiation of the many white-dwarf pairs orbiting each other in other galaxies (double white dwarfs), too numerous to resolve individually~\cite{farmer,Schneider:2000sg}. We denote its strain PSD by $S_{\rm DWD}$. We model it as
\begin{equation}
h^2\Omega_{\rm DWD}=10^{-12}\left(\frac{f}{10\,{\rm mHz}}\right)^{2/3}\exp\left[-\left(\frac{f}{0.15\,{\rm Hz}}\right)^4\right]\,.
\label{eq:DWD}
\end{equation}
Here $h=H_0/(100\,\mathrm{km\,s^{-1}\,Mpc^{-1}})$. The $f^{2/3}$ scaling is that of a population of binaries spiraling in through GW emission~\cite{phinney,regimbau_review,zhu_bbh_sgwb,ligo_gw150914_sgwb}, while the exponential cutoff reflects that white-dwarf pairs start transferring mass or merge before their GW frequency exceeds a few tenths of a Hz. This form agrees to within $\sim20\%$ with the fit of Ref.~\cite{Nishizawa:2011eq} below 20\,mHz, but extends to higher frequencies.\footnote{Recent population models predict a white-dwarf foreground $\sim10$ times larger at 1--10\,mHz, with a turnover near 10\,mHz~\cite{Staelens:2023xjn,Hofman:2024xar,farmer}. Above $\sim50\,$mHz it drops below \eqref{eq:DWD}, which is there the more conservative choice. Replacing our model by the fit of Ref.~\cite{Staelens:2023xjn} gives a nearly identical detectable mass range.}

The double white dwarfs of our own Galaxy are far louder than the extragalactic ones included in $S_{\rm DWD}$.%
\refstepcounter{footnote}\footnotetext{\label{dh:fn:pli}In more detail, for each slope $\beta$, we find the amplitude at which a GW signal $h^2\Omega_{\rm GW}\propto f^\beta$ gives $\mathrm{SNR}=5$ in the cross-correlation search \eqref{dh:eq:bgsnr}. The curve is the envelope of all such power laws. Since the stochastic GW signal is not a power law, these curves serve only as a visual guide.}%
\ With none removed, their summed power would reach an equivalent $h^2\Omega_{\rm GW}\sim10^{-10}$ in the 1--15\,mHz band, $\sim10^2$ times larger than the extragalactic foreground \eqref{eq:DWD} there~\cite{robson}. However, it comes from comparatively few nearby sources, whose number per unit frequency falls as $f^{-11/3}$~\cite{phinney,Nelemans:2001hp}. 
Below $\sim1$--$3\,$mHz, depending on the observing time, there is typically more than one pair per frequency bin, so many of them cannot be resolved individually and they form a confusion foreground. For LISA, whose sensitivity there is comparable to that of DECIGO and BBO, this sets its Galactic confusion noise~\cite{robson}. The lower edge of our mass reach comes from emission at 11--15\,mHz, where the Galactic pairs are far sparser.\footnote{Galactic double white dwarfs merge at a rate of $\sim10^{-2}\,$yr$^{-1}$~\cite{Nelemans:2001hp}, and a pair takes a time $\propto f^{-8/3}$ to inspiral from frequency $f$ to contact. At most a few hundred pairs therefore radiate above $10\,$mHz, consistent with the estimate of $\lesssim10^3$ of Ref.~\cite{Ruiter:2007xx}.
} 
We assume that they are identified and removed individually, and that any residual is fitted together with the other foregrounds. The anisotropy and annual modulation of this residual help to separate it from an isotropic background. While we have not simulated this subtraction, this choice does not have an important effect on our results: even with no subtraction at all, we calculate that the lower edge of our projected mass reach would increase by at most $\sim 10\%$.

An additional foreground arises from the combined radiation of merging pairs of black holes and neutron stars throughout the Universe (compact-binary coalescences, CBC)~\cite{phinney,regimbau_review,zhu_bbh_sgwb,ligo_gw150914_sgwb}, with PSD $S_{\rm CBC}$. We obtain this background from the GWTC-3 measurement of Ref.~\cite{gwtc3_population}. It gives $\Omega_{\rm GW}\simeq6.5\times10^{-10}$ at $f=25\,$Hz (the sum of its central estimates for binary BHs, binary neutron stars and neutron-star--BH binaries). The binaries of this population are still inspiraling at deci-hertz frequencies: a $30+30M_\odot$ BH binary merges only at $\sim70\,$Hz, and even the heaviest observed ones, of $\sim230M_\odot$~\cite{gw231123}, at $\sim20\,$Hz.\footnote{The GW frequency at the innermost stable circular orbit is $f\simeq4.4\,{\rm kHz}\,(M_\odot/M_{\rm tot})$~\cite{maggiore_vol1}.} We therefore can extrapolate this background to deci-hertz frequencies using the scaling mentioned previously:
\begin{equation}
h^2\Omega_{\rm CBC}=3.0\times10^{-10}\left(\frac{f}{25\,{\rm Hz}}\right)^{2/3}.
\label{dh:eq:cbc}
\end{equation}
Population models likewise find deviations from $f^{2/3}$ only above $\sim10\,$Hz~\cite{Perigois:2020ymr}. 

How much of this foreground can be removed is not known. Binaries loud enough to be detected individually can be subtracted from the data, leaving a fraction $r_{\rm CBC}$ of the power. Refs.~\cite{cutler_harms,yagi} find that removing neutron-star binaries above 0.2\,Hz down to a residual of $\sim10^{-5}$ is required for BBO to reach its design sensitivity to a primordial GW background. For DECIGO, Ref.~\cite{Nishizawa:2011eq} estimates a residual of $\sim5\times10^{-3}$ for neutron-star binaries above 0.045\,Hz. At lower frequencies the binaries are too numerous to resolve, below $\sim0.1\,$Hz ($\sim0.02\,$Hz) for neutron-star (BH) binaries, so there most of the foreground cannot be removed. We adopt $r_{\rm CBC}=10^{-3}$ (DECIGO) and $10^{-5}$ (BBO) at all frequencies. This is optimistic below $\sim0.1\,$Hz, but this choice matters little: with no subtraction at all ($r_{\rm CBC}=1$), the detectable mass range is unaffected beyond the percent level. 

Other astrophysical backgrounds are either resolvable or smaller, and we do not include them in our noise model.
For example, binaries of Population III stars~\cite{Kowalska:2012ba}, extreme-mass-ratio inspirals~\cite{Bonetti:2020jku}, and intermediate-mass BHs
spiraling into massive BHs~\cite{Mingarelli:2026mlp} are predicted to produce backgrounds of $h^2\Omega_{\rm GW}\sim(1$--$2)\times10^{-11}$,
$\lesssim4\times10^{-12}$ and $\sim(2$--$4)\times10^{-11}$, respectively, at 10--30\,mHz.
We verify that adding these to our foreground model has negligible impact on our projected mass reach.
A much larger intermediate-mass-BH background is possible if the capture of such BHs had assembled $\sim5\%$ of the present-day mass density of massive BHs~\cite{Mingarelli:2026mlp}, but it would consist of rare, loud chirps that could be individually resolved or identified through their non-Gaussian statistics~\cite{Mingarelli:2026mlp}. GWs from neutron-star--white-dwarf binaries lie an order of magnitude below the white-dwarf background~\cite{Cooray:2004ae}, and core-collapse supernovae~\cite{Buonanno:2004tp,Crocker:2017agi} also contribute negligibly. 

Detecting the primordial GW background from inflation is a central science goal of both BBO and DECIGO~\cite{corbin_cornish,kawamura_decigo}. For single-field slow-roll inflation with a standard post-inflationary thermal history, in which these modes reenter the horizon during radiation domination, measurements of the tensor-to-scalar ratio~\cite{BICEP:2021xfz} constrain the primordial background to be $h^2\Omega_{\rm GW}\lesssim4\times10^{-17}$ at these frequencies~\cite{Watanabe:2006qe,planck18}. This lies below the residual binary foregrounds we assume and far below the superradiance signal. Not every background need be this small, however: some cosmological backgrounds still allowed by current bounds, e.g., from cosmic strings~\cite{KAGRA:2021kbb,Buchmuller:2023aus}, phase transitions~\cite{Caprini:2019egz}, or a blue-tilted inflationary spectrum~\cite{Galloni:2022mok}, could exceed the cloud signal at these frequencies. Of course, these would add to the cross-spectrum mean just as the extragalactic clouds do, so detecting correlated power would not by itself show that it comes from superradiant clouds. The cloud signal could in principle be distinguished from these other backgrounds by its spectral shape, which is set by the axion mass and the BH population, with sharp cutoffs set by the range of BH masses and couplings that host clouds.

Let us now consider instrumental noise. DECIGO and BBO each include a pair of triangular laser interferometers at the same position in orbit, rotated by $60^\circ$ with respect to each other (see Fig.~\ref{dh:fig:hero}), in addition to two distant units, which are not co-located~\cite{yagi,corbin_cornish}. Each triangle acts as two L-shaped interferometers and so provides two data channels,\footnote{These are the combinations often called $A$ and $E$. We neglect the third, $T$, whose response to GWs is suppressed below $\sim c/(2\pi L)$, with $L$ the arm length. This can only lower the SNR, mainly for BBO above $\sim1\,$Hz.} each giving a time series of the measured strain, which is the sum of its own instrumental noise and of all GWs passing through. The instrumental noise is dominated above $\sim0.2\,$Hz by photon shot noise in the laser readout, and at lower frequencies by forces acting on the interferometer mirrors (radiation-pressure fluctuations and residual accelerations)~\cite{yagi,kawamura_decigo}. Let $S_h$ be the instrumental noise PSD per effective L-shaped interferometer.\footnote{We use the convention of Refs.~\cite{yagi,isoyama}.} We adopt the DECIGO and BBO noise curves of Ref.~\cite{yagi}. A single data channel then carries the sky-averaged instrumental noise $5S_h$,\footnote{The noise curves of Ref.~\cite{yagi} are not sky-averaged. Averaged over sky position and polarization, an L-shaped interferometer responds to a GW with $1/5$ of the power it receives at optimal orientation, so in sky-averaged units its noise is $5S_h$~\cite{yagi}.} plus the binary foreground 
\begin{equation}
S_{\rm b}=S_{\rm DWD}+r_{\rm CBC}S_{\rm CBC} \,.
\end{equation}
The extragalactic cloud background $S_{\rm xg}$ of \eqref{dh:eq:sxg} adds a further term, which dominates the noise over much of the frequency range in which it is emitted.
Below,
we treat the binary foreground $S_{\rm b}$ as known, so that any excess correlated power is attributed to the clouds. In practice, \eqref{eq:DWD} and \eqref{dh:eq:cbc} are population estimates whose amplitudes are uncertain (although the detectable mass range depends only weakly on them), so a real search would have to fit the foreground together with the stochastic signal.

\subsection[Cross-correlation search and mass reach]{Cross-correlation search and mass reach}\label{dh:sec:ccsearch}

We now use this noise model to ask whether DECIGO and BBO can detect the extragalactic cloud background, as a stochastic signal. 

We assume that the data channels of both co-located interferometers of each mission are recorded continuously for an observing time $T$, which we take to be $T=4\,$yr throughout. We consider the idealized scenario in which the instrumental noise of the two triangles is uncorrelated, whereas a GW background reaches both.\footnote{Because the two units fly together, magnetic, thermal or solar-wind disturbances could correlate their noise~\cite{Boileau:2022uos,Sun:2026dsp}. Such correlated noise adds to the cross-spectrum mean just as the cloud background does, and it does not average down with observing time. We are not aware of an estimate of its size for DECIGO or BBO. Our mass reach depends on it only weakly, since over most of the range the stochastic signal exceeds the instrumental noise. For example, if $1\%$ of $5S_h$ were correlated, and we required the cloud signal to exceed the correlated noise in the search, the lower edge of our mass reach would be unchanged and the upper edge would instead be $\sim9\times10^{-12}\,$eV.} The search cross-correlates the data of a channel of one triangle with those of a channel of the other. The cross-correlation between such a pair therefore suppresses the noise and leaves the common background power, such that the cross-spectrum has mean proportional to $S_{\rm xg}+S_{\rm b}$. In more detail, of the four possible pairs of channels, only two carry independent information. Labeling these pairs by $p=1,2$, the optimally filtered cross-correlation SNR, assuming Gaussian, stationary signal and noise, is~\cite{allen_romano,corbin_cornish,romano_cornish}
\begin{equation}
\begin{split}
\mathrm{SNR}^2={}&2T\sum_p\int\dd f\frac{\gamma_p^2S_{\rm xg}^2}{(5S_h+S_{\rm b}+S_{\rm xg})^2+\gamma_p^2(S_{\rm b}+S_{\rm xg})^2}.
\end{split}
\label{dh:eq:bgsnr}
\end{equation}
Here $\gamma_p$ is the fraction of an isotropic background's power that appears in both channels of a pair, set by their relative orientation in the detector plane. When the two channels respond identically to every incoming wave, $\gamma_p=1$. Because the triangles are co-located, $\gamma_p$ is close to its maximum at low frequency, and falls at high frequency, once the GW wavelength is no longer much longer than the interferometer arm length $L$~\cite{allen_romano,corbin_cornish}. The arms of DECIGO (BBO) are $10^3\,$km ($5\times10^4\,$km) long~\cite{yagi}, so this cutoff is $\sim50\,$Hz ($\sim1\,$Hz). Over the detectable mass range, we therefore have $\gamma_p \approx 1$ for DECIGO while $\gamma_p$ varies nontrivially with frequency for BBO. In the latter case we compute $\gamma_p$ following Ref.~\cite{corbin_cornish}.

We show the resulting SNR as a function of axion mass in Fig.~\ref{dh:fig:bkgreach}. 
The background is detectable at $\mathrm{SNR}\ge5$ for $\mu\simeq2.3\times10^{-13}$--$1.2\times10^{-11}\,$eV with both DECIGO and BBO. In fact, most of this mass reach is retained with only one day of observation, for which we find $2.3\times10^{-13}$--$9.6\times10^{-12}$\,eV for DECIGO and $2.3\times10^{-13}$--$9.8\times10^{-12}$\,eV for BBO (see Fig.~\ref{dh:fig:reach1day}).
At the upper edge, the signal comes mainly from the $544\to322$ transition in clouds around the lightest BHs, born with $M_0\simeq5M_\odot$, $\alpha_0\simeq0.43$ and natal spins $\chi_0\gtrsim0.8$ at redshifts $z\sim1$--6 (see Fig.~\ref{dh:fig:contrib}).
The lower edge is set by the heaviest BHs, which we cap at $45M_\odot$: at $\mu$ below this edge, even the heaviest BH clouds no longer produce detectable emission.
In App.~\ref{dh:app:results} we show which BHs contribute to the SNR across the detectable mass range. 

Finally, our forecasts rely on cross-correlating two detectors with independent noise. LISA, which is most sensitive at millihertz frequencies~\cite{robson}, consists of a single triangle of spacecraft, but it can still search for a stochastic background by modeling its instrumental noise jointly with the signal across its data channels~\cite{adams_cornish}.\footnote{Alternatively, LISA could cross-correlate its data with those of another detector, such as the proposed Taiji~\cite{taiji} or TianQin~\cite{tianqin}, although their separations from LISA, $\gtrsim0.3\,$AU, exceed the GW wavelength at the tens of millihertz relevant here, which suppresses their overlap function.} It is most relevant here to the lightest axions in our range, whose backgrounds peak at a few tens of millihertz. There, their PSD is at most $\sim1\%$ of LISA's instrumental noise~\cite{robson}, yet with perfectly known noise we estimate that these backgrounds could be detected in four years.
For known noise, we compute LISA's SNR with the standard estimate for a single detector, whose two channels have uncorrelated noise~\cite{Caprini:2019pxz,Flauger:2020qyi,Smith:2019wny}. Our spectra give $\mathrm{SNR}\simeq20$ for $T=4\,$yr at $\mu\simeq3.5\times10^{-13}\,$eV.
In practice, because the signal is only $\sim1\%$ of the noise, a $5\sigma$ detection would require the part of the noise spectrum that mimics the signal to be known to $\sim0.2\%$, and an extragalactic white-dwarf foreground of similar size~\cite{Staelens:2023xjn} to be modeled. Based on LISA Pathfinder data this may be unlikely to be achieved~\cite{Muratore:2023gxh}.
In any case, these masses are already tentatively excluded by spin-down bounds, as we discuss in Sec.~\ref{dh:sec:spindown}.

\subsection{Dependence on BH population model}\label{dh:sec:reach}

The stochastic signal depends on how many BHs are born at each mass, redshift and spin. We test the dependence of the SNR of a DECIGO or BBO search for this signal on the BH population properties by changing one ingredient of our fiducial population model at a time:

\begin{enumerate}
    \item[(i)] The metallicity of star formation, scaled up or down by a factor of 2 or replaced by two other reconstructions of the star-formation history: an analytic model whose parameters were chosen so that population synthesis reproduces the rate and chirp masses of the binary-BH mergers observed by LIGO--Virgo~\cite{neijssel19}, and a model built from galaxy surveys, in its low- and high-metallicity variants~\cite{chruslinska19}.

    \item[(ii)] BH formation, using a rapid instead of a delayed supernova model~\cite{fryer12}, a pair-instability cutoff of 40 or $50M_\odot$ instead of $45M_\odot$, or a Galactic-like mass function that ends at $30M_\odot$.

    \item[(iii)] The overall BH yield, halved or doubled.

    \item[(iv)] The natal spins, using distributions fitted to merging BHs, uniform in $[0,0.5]$ or in $[0.5,1]$, or letting only a fraction $f=0.3$, $0.1$ or $0.03$ of BHs be born spinning (with spins uniform in $[0,1]$, and the rest nonrotating).

    \item[(v)] The minimum BH mass $M_{\min}$, which we vary from 2.5 to $6M_\odot$.
\end{enumerate}

We show the GW spectra, SNR curves, and detectable mass ranges under these systematic modeling variations in Figs.~\ref{dh:fig:bkgvariants} and~\ref{dh:fig:reachvariants}.
Most of these change the amplitude of the extragalactic background but barely move the detectable axion mass range. Indeed,
since the signal is orders of magnitude above the noise at the GW frequencies of interest, even large variations in the GW spectrum amplitude do not appreciably modify the mass reach. The range of detectable masses ends where the BH population can no longer supply superradiant clouds that radiate within the age of the Universe and, at the upper edge, that are born below our cut $\alpha_0\le0.45$.
Since the lower edge comes from the heaviest BHs, it is mildly sensitive to the pair-instability cutoff: changing the cutoff from $45$ to $40M_\odot$ ($50M_\odot$) raises (lowers) the edge to $2.6\times10^{-13}\,$eV ($2.1\times10^{-13}\,$eV). The Galactic-like mass function, which has fewer heavy BHs, raises it to $3.4\times10^{-13}\,$eV. 

The upper edge is instead set by the lightest BHs, which reach a given coupling $\alpha_0\propto M_0\mu$ at the largest $\mu$. It therefore depends on the minimum BH mass (Fig.~\ref{dh:fig:reachvariants}) but hardly on how many BHs form.
Indeed, the edge sits where a BH of mass $M_{\min}$ reaches $\alpha_0\simeq0.43$, just below our cut $\alpha_0\le0.45$, so $\mu_{\max}\propto1/M_{\min}$. While $M_{\min}$ is quite uncertain, the LIGO--Virgo--KAGRA (LVK) collaboration has observed compact objects of $\sim2.5$--$4.5M_\odot$, likely BHs, in the mass gap between neutron stars and the BHs found in X-ray binaries~\cite{LIGOScientific:2020zkf,LIGOScientific:2024elc}. We find that lowering $M_{\min}$ from our fiducial $5M_\odot$ to $2.5M_\odot$, for example, raises the upper edge from $1.2$ to $2.1\times10^{-11}\,$eV for DECIGO (Fig.~\ref{dh:fig:reachvariants}). The rapid supernova model, which makes fewer BHs just above $5M_\odot$, lowers it to $1.0\times10^{-11}\,$eV for the same reason. 

The stochastic signal scales with the BH yield and star-formation normalization and depends strongly on the number of $\gtrsim30M_\odot$ BHs at $z\lesssim2$. The spread of metallicities at fixed redshift controls the number of $\gtrsim30M_\odot$ BHs. At $\mu=7.8\times10^{-13}\,$eV, giving all stars at a given redshift the mean metallicity lowers the peak of the background by a factor of $\sim3$. The metallicity history of Ref.~\cite{neijssel19} lowers it by a factor of $\sim1.6$. We also test three alternative star-formation histories from Ref.~\cite{vangioni15}, two fitted to the galaxy luminosity function and one to the gamma-ray-burst rate.
These raise the peak $h^2\Omega_{\rm GW}$ by up to $\sim50\%$. As discussed above, these variations in the signal do not have an important impact on the mass range: for the DECIGO search, halving or doubling the BH yield, or varying the metallicity or the history of star formation, does not move the largest detectable axion mass by more than a few percent.\footnote{For simplicity, in all systematic variations of the BH population model we keep the compact-binary foreground $S_{\rm CBC}$ fixed, although in reality a population with more BHs would also produce more merging binaries.} 

Natal spins, by contrast, strongly affect the detectable mass range, because the clouds which set the upper edge form at large couplings, where SR requires the highest spins. We test two alternatives to our uniform natal-spin distribution, each fitted to the spins of the BH mergers observed by LVK~\cite{nsw,gwtc3_population} (Fig.~\ref{dh:fig:natalspins}). These favor low spins and lower the upper edge to $\sim10^{-11}\,$eV. 
We also consider populations in which only a fraction of BHs is born spinning, with uniformly distributed spins, and the rest nonrotating. Even if this fraction is only $3\%$, the stochastic signal remains detectable up to $9.7\times10^{-12}\,$eV. 

As an extreme scenario, some models of stellar angular-momentum transport predict that most BHs are born nearly nonrotating, with $\chi_0\sim0.01$~\cite{fuller_ma}. If all BHs were born this way, no cloud would grow and there would be no GW background at all. However, this prediction rests on a prescription for magnetic angular-momentum transport inside massive stars~\cite{fuller_piro_jermyn} whose calibration is debated~\cite{eggenberger19}. Moreover, even in these models, stars with chemically homogeneous evolution and stripped helium stars spun up by tides from a close binary companion still form rapidly spinning BHs~\cite{fuller_ma,Bavera:2020inc}. As shown above, our signal remains detectable if as few as $3\%$ of BHs are born spinning. In addition, a population of nearly nonrotating BHs is disfavored both by the spins of merging binary BHs observed by LVK~\cite{LIGOScientific:2025slb,Adamcewicz:2025phm} and, more weakly, by the high spins of BHs in X-ray binaries~\cite{wm}.\footnote{Specifically, the GWTC-4 catalog~\cite{LIGOScientific:2025slb} shows no support for a subpopulation with $\chi\lesssim0.01$, nor for one in which only one BH of a pair spins, as tidal spin-up would predict. Most binaries instead appear to contain two BHs with $\chi\approx0.1$~\cite{Adamcewicz:2025phm} (see also Ref.~\cite{gwtc3_population}, which finds half of the spins below $\chi\simeq0.25$). X-ray binaries are a weaker test because their BHs may have been spun up by tides on their progenitors or by accretion.} We therefore do not consider it further. On the other hand, as a pessimistic benchmark we take spins drawn uniformly between 0 and 0.5. In this case, the 322 level grows only for $\alpha_0\lesssim0.27$ and we are not sensitive to masses above $\sim 6.7\times10^{-12}\,$eV.

\section{Ground-based detection}
\label{dh:sec:ground}

For axion masses $\mu\gtrsim2\times10^{-12}\,$eV, the stochastic signal peaks at $\sim1$--$10\,$Hz, overlapping the low-frequency band of the proposed ground-based detectors Einstein Telescope and Cosmic Explorer. Below, we show that these instruments could also detect this signal, with SNR up to a few hundred, although their reach depends more strongly on natal spins and on removing the merger foreground. We also show that Advanced LIGO is not sensitive enough to detect the signal.

The cross-correlation SNR of the two detectors of Cosmic Explorer, or of Advanced LIGO, is as in~\eqref{dh:eq:bgsnr}, except that the two detectors are not co-located, so their overlap function $\gamma_p$ depends on their separation as well as their relative orientation. Cosmic Explorer is a proposed pair of L-shaped interferometers with $40\,$km and $20\,$km arms~\cite{ce_horizon}. Since the Cosmic Explorer site is not yet decided~\cite{ce_mpsac}, for concreteness we place the $40\,$km detector at the Hanford site and the $20\,$km detector at the Livingston site, with the LIGO arm orientations. (Other placements could give a much smaller SNR.) Advanced LIGO operates two $4\,$km L-shaped interferometers at these sites~\cite{aligo,aligo_o4}. 
The location and configuration of the proposed Einstein Telescope are also under study~\cite{et_science_2025}. We fiducially assume one triangular detector at the candidate site in Sardinia, made of three $10\,$km interferometers with $60^\circ$ opening angles.\footnote{Two separated L-shaped detectors are an alternative~\cite{et_coba}.}

The main astrophysical foreground in the $\sim1$--$10\,$Hz band comes from mergers of binary BHs and neutron stars (cf.~\eqref{dh:eq:cbc}). Its power is well below the instrumental noise, at most $\sim5\%$ of it for Einstein Telescope (near $7\,$Hz) and $\sim20\%$ for Cosmic Explorer (near $15\,$Hz). Recall that for DECIGO and BBO, we find that subtracting this foreground is not necessary to achieve nearly the full mass reach. For the ground-based detectors the foreground 
is brighter than the cloud signal, e.g., by factors of $\sim3$ (Einstein Telescope) and $\sim10$ (Cosmic Explorer) at the frequencies that contribute most to the SNR.
It must therefore be modeled, and can be suppressed, e.g., by subtracting mergers that are detected individually. Ref.~\cite{sachdev_subtraction} finds that a network of Einstein Telescope and Cosmic Explorer detectors would leave only $\sim1\%$ of binary BH mergers unresolved, but $\sim25\%$ of binary neutron star mergers. However, Ref.~\cite{zhou_subtraction} showed that, once the errors on the measured source parameters are included, subtraction lowers the foreground only by factors of $\lesssim3$. Even so, the residual is expected to be a smooth function of frequency, unlike the cloud spectrum, and can be fitted together with it. For simplicity, we assume that the merger foreground is fully removed.

\begin{figure*}[t]
\centering
\includegraphics[width=0.8\textwidth]{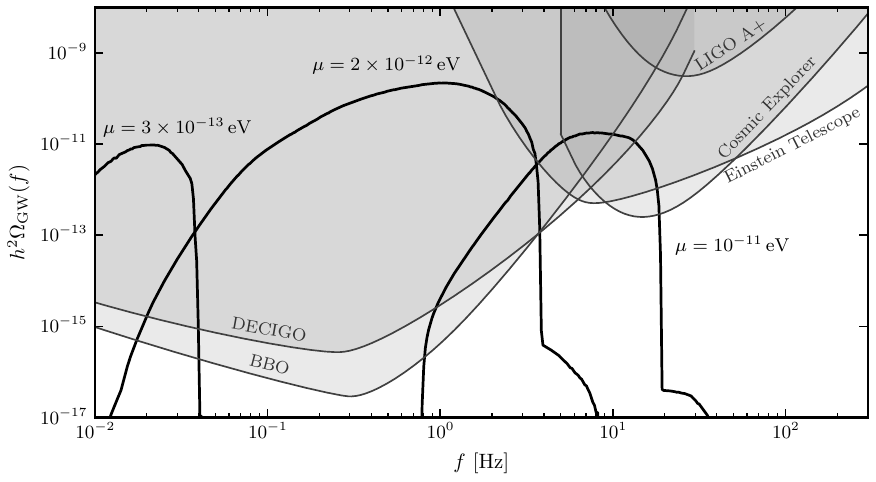}
\caption{Spectra of the stochastic GW signal (black) for the axion masses $\mu=3\times10^{-13}$, $2\times10^{-12}$ and $10^{-11}\,$eV. We also indicate the power-law-integrated sensitivities of DECIGO, BBO, Einstein Telescope, Cosmic Explorer and LIGO A+ (shaded). The DECIGO and BBO curves include the white-dwarf and residual merger foregrounds of Fig.~\ref{dh:fig:omega}. For ground-based detectors we assume the merger foreground is fully subtracted.
}
\label{dh:fig:omegaground}
\end{figure*}

We keep $T=4\,$yr and the noise assumptions of Sec.~\ref{dh:sec:ccsearch}. To account for the $40\,$km and $20\,$km Cosmic Explorer detectors, we allow the two detectors of a pair $p=(a,b)$ to have different one-sided instrumental strain noise, $S_{h,a}$ and $S_{h,b}$. We set $S_{\rm b}=0$, so \eqref{dh:eq:bgsnr} becomes
\begin{equation}
\begin{split}
&\mathrm{SNR}^2\simeq2T\sum_p\int\!\dd f\\
&\quad\times\frac{\gamma_p^2S_{\rm xg}^2}{(5S_{h,a}+R_aS_{\rm xg})(5S_{h,b}+R_bS_{\rm xg})+\gamma_p^2S_{\rm xg}^2},
\end{split}
\label{dh:eq:groundsnr}
\end{equation}
where $R_a$ is $1$ for right-angle arms and $3/4$ for the $60^\circ$ arms of Einstein Telescope. 
The detectors of a pair need not be co-located or aligned, so now $\gamma_p$ can be below unity even at low frequency. We compute $\gamma_p(f)$ from the detector geometry~\cite{allen_romano}.\footnote{At low frequency, $\gamma_p\sim-0.89$ for Hanford--Livingston, which is also our Cosmic Explorer pair, and $\gamma_p=-3/8$ for Einstein Telescope pairs~\cite{regimbau_et_mdc}.} For the instrumental noise of Cosmic Explorer, we take the design curves of Ref.~\cite{ce_curves}. For Advanced LIGO, we consider its design sensitivity~\cite{aligo_design_curve} as well as the projected one of its A+ upgrade~\cite{aplus_design}, planned for the O5 observing run, which improves its strain sensitivity by a factor of $\sim2$~\cite{lvk_observing_scenarios}.
For each Einstein Telescope interferometer, we use the combined low- and high-frequency ET-D curve~\cite{et_d,et_d_file}.\footnote{The ET-D curve is quoted as if each interferometer had perpendicular arms. We account for the weaker response of the $60^\circ$ arms through $R_a$ and $\gamma_p$ in~\eqref{dh:eq:groundsnr}. The DECIGO and BBO curves of Ref.~\cite{yagi} instead describe effective right-angle interferometers, so no such factor appears in~\eqref{dh:eq:bgsnr}.}\textsuperscript{,}\footnote{These noise curves start at $5\,$Hz for Cosmic Explorer and Advanced LIGO and at $1\,$Hz for Einstein Telescope, and we neglect the signal below. This cut sets the lower edge of the Cosmic Explorer range, which would extend to $\sim2.8\times10^{-12}\,$eV if its sensitivity continued below $5\,$Hz.}
In Fig.~\ref{dh:fig:omegaground} we compare the extragalactic spectrum at three axion masses with the detector sensitivities.

As the ground-based observatories are sensitive to higher frequencies than DECIGO and BBO, their reach is limited to larger axion masses (see Fig.~\ref{dh:fig:bkgreach}), with the lower edge set by the clouds with the largest $\alpha_0$, at our cut. In particular, we find that 
neither Cosmic Explorer nor Einstein Telescope detects the background unless we include the clouds with $\alpha_0>0.2$, where our calculation is least certain.
With all clouds born below our cut $\alpha_0\le0.45$, Cosmic Explorer probes $\mu\sim3.2\times10^{-12}$--$1.2\times10^{-11}\,$eV at $\mathrm{SNR}\ge5$, with peak SNR $\sim210$, while the idealized Einstein Telescope triangle reaches $\mu\sim1.9\times10^{-12}$--$1.2\times10^{-11}\,$eV, with peak SNR $\sim390$.\footnote{We assume that the noise in the three Einstein Telescope interferometers is uncorrelated. Because they share a site, ground motion and magnetic fields disturb all three together. Estimates find that this common noise would exceed the planned sensitivity to backgrounds up to $\sim20\,$Hz, unless it is strongly reduced~\cite{janssens_nn_2022,janssens_nn_2024,janssens_schumann}. The two Cosmic Explorer sites are far apart and avoid this noise, but magnetic fields excited by lightning are correlated across the Earth and can affect distant detectors~\cite{thrane_schumann,Janssens:2022tdj}. They can be measured with magnetometers and partly subtracted~\cite{Coughlin:2018tjc}, and we neglect them.} By contrast, neither Advanced LIGO at design sensitivity nor its A+ upgrade would detect the background at any mass.
We show the dependence of the mass reach on BH population modeling assumptions in 
Fig.~\ref{dh:fig:reachvariantsground}. We remark that the reach of the ground-based instruments is more sensitive to natal spins than that of DECIGO and BBO, with neither detecting the GW signal if no BH is born with spin above $0.5$.

\section{Comparison with spin-down constraints}\label{dh:sec:spindown}
\label{dh:sec:related}
Let us now discuss how our projected sensitivity to the stochastic GW signal compares to the limits from analyses of BH spins.

A growing cloud takes angular momentum from its BH, so a BH that is observed to spin fast, and has existed for longer than the cloud's growth time, excludes the scalar masses at which a cloud would have spun it down~\cite{arvanitaki_mergers,abh}. The largest $\mu$ that a spin-down analysis can constrain is set by the SR condition, i.e., a level with azimuthal number $m$ grows only while $\omega<m\Omega_H$. SR thus stops once the BH spin falls to a threshold that is increasing with $\alpha$. Once this threshold approaches the measured spins, the data no longer exclude spin-down. The resulting upper limit on $\mu$ therefore depends on the measured BH masses and spins, and on which levels an analysis includes. 

Spin-down constraints have been obtained using two sources of spin data. First, the X-ray spectrum of the accretion disks around X-ray binaries gives the spins of individual BHs. Ref.~\cite{wm} used these data to exclude $\mu\simeq2\times10^{-13}$--$6\times10^{-12}\,$eV, restricting to the levels with $m\le2$ (Ref.~\cite{hoof} uses $m=1$ only).\footnote{A prior analysis in Ref.~\cite{abh} also included the levels with $m=3$ to $5$, obtaining $\mu \lesssim2\times10^{-11}\,$eV. This result is not robust, as it did not account for the scattering of particles in the $m=3$ and $4$ levels into higher levels, which could drain these clouds~\cite{wm}. In addition, Ref.~\cite{abh} did not account for SG.}
Second, the GWs from merging binary BHs also carry information about their spins. A single detection measures the two BH spins only loosely, since the signal depends mainly on one combination of them. Combining many detections, however, determines how spins are distributed among merging BHs. Fitting this distribution to the GWTC-5 catalog while allowing for spin-down, including levels up to $m=6$, Ref.~\cite{nsw} excludes $1.7\times10^{-14}$--$3.3\times10^{-12}\,$eV at $95\%$ credibility ($2.5\times10^{-14}$--$2.2\times10^{-12}\,$eV with a Jeffreys prior on $\mu$). 

No spin-down analysis to date has accounted for SG, so these bounds must be revised. It is plausible, however, that SG changes these bounds little. Ref.~\cite{fr} finds that SG leaves the 211 spin-down unchanged, because it acts only once 211 is nearly full, by which time the BH has already spun down. It makes the 322 spin-down start earlier, because 211 seeds 322 instead of leaving it to grow from a single quantum. This alone would tighten bounds that rely on 322. However, because SG drains 322, the 322 cloud then spins the BH down considerably more slowly, and the absorbed partners return part of the cloud's energy to the BH, leaving its final spin slightly higher~\cite{fr}. The net effect on population bounds has not been computed.

Even if SG does not modify these bounds appreciably, the spin measurements themselves remain uncertain, with X-ray spins especially fragile.
X-ray spin estimates are obtained by fitting either the disk's thermal spectrum or its reflection features, such as the broadened iron line.
Both require a model of the inner disk and of the hot corona above it, and their systematic errors are typically comparable to or larger than the quoted statistical ones~\mbox{\cite{reynolds_spin}}.\footnote{For example, Ref.~\cite{nsw} notes that the spin posteriors of several of the highest-spin BHs behind the X-ray-binary exclusions pile up against the extremal value $\chi=1$, a possible sign of mismodeling. For Cyg~X-1, fits to the same data with different disk and corona models allow $\chi<0.2$ instead of $\chi\gtrsim0.9$~\cite{cyg_spin,cyg_reflection}. Also, the upper edge of the $m\le2$ exclusion of Ref.~\cite{wm} rests on a single source, GRS~1915+105, whose best-fit spin ranges from $0.4$ to $0.99$ depending on the assumed system parameters~\cite{Mills:2021dxs}.} 

Spin measurements from GWs~\cite{ng,nsw,caputo_gw231123} do not require disk modeling but come with their own assumptions.
The population fit of Ref.~\cite{nsw} assumes a parametric birth-spin distribution and a distribution of delays between BH formation and merger, which sets the time available for spin-down. That work finds the exclusion robust to the alternative distributions it tested.
The exclusion relies on several high-spin events, some of whose measured spins depend strongly on the waveform model, e.g., GW231123~\cite{Dhani:2024jja,gw231123}.
It also assumes that the measured spins were present at birth rather than acquired later through accretion or earlier mergers, and that the companion did not disrupt the cloud, though Ref.~\cite{nsw} finds this to be a minor effect for the events that drive its exclusion.

As we show in this work, the stochastic background of transition lines is a complementary probe of the mass range $\mu\simeq2\times10^{-13}$--$10^{-11}\,$eV, which covers much of the mass range tentatively excluded by spin-down bounds, and extends into unconstrained parameter space above $\sim6\times10^{-12}\,$eV, provided relativistic corrections stay modest for $\alpha_0\le0.45$.

\section{Discussion}\label{dh:sec:discussion}

In this work we show that the gravitational self-interaction turns superradiant axion clouds into long-lived sources of transition radiation, offering a GW probe of QCD axions at unconstrained masses near $10^{-11}\,$eV. 

SG suppresses the annihilation signal of superradiant clouds, but makes coexisting levels radiate GW lines at the differences of their frequencies. Once the 211 level has depleted, 322 feeds the $n44$ levels, and the resulting $n44\to322$ lines radiate efficiently, being mass-quadrupole transitions. Summing over cosmic history, we show that the lines form a background at $\sim0.01$--$30\,$Hz with $h^2\Omega_{\rm GW}\simeq2.2\times10^{-10}$. In these lines, each cloud radiates $\gtrsim10^{-5}$ (for $\alpha_0\gtrsim0.1$) of the energy that its 211 level would radiate by annihilation without SG, but in the deci-hertz band, detectors with strain sensitivity similar to that of ground-based detectors reach $\Omega_{\rm GW}$ $\sim10^9$ times smaller. As a result, we demonstrate that cross-correlating the co-located units of the DECIGO or BBO detectors could allow one to detect this background with $\mathrm{SNR}\ge5$ for QCD axion masses between $m_a\simeq2\times10^{-13}$ and $\sim1.2\times10^{-11}\,$eV, and with SNR as large as $\sim 10^4$ at intermediate masses. On the ground, Einstein Telescope and Cosmic Explorer could also detect it, from $m_a\sim2\times10^{-12}$ and $\sim3\times10^{-12}\,$eV, respectively, up to $\sim10^{-11}\,$eV. The ground-based ranges and the top of the DECIGO and BBO range, above $\sim6\times10^{-12}\,$eV, rely on clouds born at large $\alpha_0$, and are thus the most sensitive to relativistic corrections to the SG scattering rates.

We find that the DECIGO and BBO mass range is robust and conservative with respect to astrophysical uncertainties, and so, to a lesser extent, are those of Einstein Telescope and Cosmic Explorer. The lower edge of the DECIGO and BBO range is set by the heaviest BHs and is sensitive to the pair-instability cutoff.
Its upper edge is set by the lightest BHs (and our cut on $\alpha_0$), so lighter BHs can only extend the mass reach. Lowering the minimum BH mass from $5M_\odot$ to $2.5M_\odot$, the lightest of the likely BHs observed by LVK, raises it to $2.1\times10^{-11}\,$eV. The other characteristics of the cosmological BH population, such as the natal-spin distribution, the fraction of BHs born spinning, the metallicity of star formation, the supernova model and the overall BH yield, do not affect the upper edge beyond the $\mathcal{O}(10\%)$ level. 
This range does require that some BHs be born spinning. In our pessimistic benchmark, where no BH is born with spin above $\sim0.5$, the mass reach does not extend beyond $6.7\times10^{-12}\,$eV, and Einstein Telescope and Cosmic Explorer detect nothing. Such a population is, however, disfavored by the spins above $0.9$ of BHs in X-ray binaries~\cite{wm}. Moreover, with natal-spin distributions fitted to GW data, the mass reach still extends to $\sim10^{-11}\,$eV.

Our work opens up a number of avenues for future exploration. Our projected mass reach extends beyond the existing spin constraints from GW catalogs~\cite{nsw} and X-ray binaries~\cite{wm}. However, both analyses ignore SG and should be revisited. In addition, the X-ray-binary bounds remain limited by systematic uncertainties in the spin measurements. 

Also, while in this work we have focused on the QCD axion, the masses we find detectable would be the same for more weakly coupled ALPs, as well as for more strongly coupled ones, unless the axion decay constant is small enough that the quartic self-interaction becomes important. Subject to our assumptions on the BH population and the SG rates, a nondetection of the stochastic signal would therefore exclude the QCD axion across this mass range. A detection, however, could not distinguish it from such ALPs, although the spectral shape could potentially constrain $f_a$ where the quartic matters. Since the axion WGC disfavors QCD axions this light, it would more plausibly point to an ALP. Future work should compute the reach in the $(m_a,f_a)$ plane.

The most important limitation of our analysis is that our forecasts rest on SG scattering rates computed at leading order in $\alpha$. While this is accurate for the light axions, for $m_a\gtrsim6\times10^{-12}\,$eV every cloud has $\alpha\gtrsim0.2$, where the strong gravity near the BH changes the SG absorption rates by up to factors of a few~\cite{bgsw}. To avoid still larger corrections, in this work we have restricted to clouds with $\alpha_0 \le 0.45$. A complete relativistic treatment requires computing these rates with perturbation theory on the Kerr background. We estimate that the amplitude of the background at high masses, and thus the SNR in Einstein Telescope and Cosmic Explorer, could change by factors of order unity but that the detectable mass ranges are unaffected beyond tens of percent (Fig.~\ref{dh:fig:ratevariants}). We carry out the relativistic calculation in forthcoming work~\cite{benabou_inprep}. Preliminary results indicate that the detectable mass ranges agree with our fiducial ones to within $\sim10\%$.

In addition, our calculation of the extragalactic background power conservatively does
not include cloud evolution beyond the time when the 433 level grows, a choice which should be relaxed in future work.
For clouds born at $\alpha_0\gtrsim0.15$, the 433 level grows mainly through $322+322\to433+{\rm BH}$ within the age of the Universe and feeds higher levels whose transitions add further lines. 
We do not follow this phase because 433 opens a much larger network of channels among higher levels, each needing relativistic inputs at large coupling. Further, much of the resulting emission can come from scatterings in which the partner lands almost exactly on another bound level. The rate of such a resonantly enhanced process depends sensitively on the small energy mismatch between the two, and after 433 grows these mismatches can be smaller than the accuracy of our level energies, so we cannot yet compute the emission reliably.

On the other hand, whatever extra radiation this later evolution produces, kinematics prevents the mass reach from growing without bound. Superradiant growth of a level with azimuthal number $m$ requires $\alpha\lesssim m\,\Omega_H GM\le m/2$, and the fastest growth time over all $m$ is $\simeq10^7e^{3.68\alpha}GM$~\mbox{\cite{arvanitaki_dubovsky,ellis}}. Growing a cloud from a single quantum to a macroscopic occupation (which takes $\sim170$ $e$-folds) within the age of the Universe requires $\alpha\lesssim8$, so that no cloud forms around BHs heavier than $5M_\odot$ above $m_a\simeq2\times10^{-10}\,$eV.

In our analysis we treat every BH as isolated and neglect accretion, which we estimate to be negligible. However, many real BHs have companions. Mass transfer from a companion can spin up the BH and let SR regrow a cloud, mostly adding emission, while tides, orbital resonances or a merger can perturb or end a cloud's evolution, removing it. Because DECIGO and BBO detect the stochastic GW signal far above threshold over most of their axion mass range, losing even most clouds would narrow their detectable mass range only modestly. (The mass ranges of ground-based detectors would narrow more.) The emission we include from the clouds that set its upper edge ends soon after BH formation, and only the lower edge, set by the oldest clouds, depends appreciably on how long clouds survive. A realistic treatment which evolves the cloud together with the orbit merits further study.

Beyond the cosmological population of BHs we study here, Galactic BHs also host clouds whose transition lines could be resolved individually, given the proximity of these sources. The Galactic lines and the stochastic extragalactic background are therefore a correlated signal of QCD axions in the $\sim 10^{-12}$ to $\sim 10^{-11}$\,eV mass range, overlapping at deci-hertz GW frequencies. The background for the Galactic signal includes detector noise, the binary foreground, the unresolved lines of the Galactic clouds themselves, and, crucially, the extragalactic cloud background computed here. 
As discussed above, we have derived a lower limit on the extragalactic background, while additional power from emission after the 433 level grows, including all transition emission from clouds born at $\alpha_0>0.45$, which we have omitted from our analysis, may be non-negligible. In order to forecast the number of Galactic lines detectable by DECIGO and BBO, these contributions to the extragalactic spectrum must therefore be determined. Note that a few lines from clouds in nearby galaxies may also be individually resolvable.

If the Galactic signal is sufficiently strong, it could also provide a transition-radiation signature accessible to single-detector
missions,
such as the DECIGO 
precursor B-DECIGO (planned to launch in the 2030s)~\cite{isoyama} and a single kilometer-scale detector of the Atom Interferometer 
Observatory and Network~\cite{aion}, or the proposed Atomic Experiment for Dark Matter and Gravity Exploration in Space~\cite{aedge}.
Without a second detector with independent noise, the extragalactic signal could not be searched for by cross-correlation as studied here and would instead have to rely on a precise model of the instrumental noise.
A resolvable line, in contrast, can be integrated coherently in one detector. We study the Galactic signal, together with the resolvable extragalactic lines, and its detectability in Ref.~\cite{benabou_inprep}.

\medskip\textbf{\textit{Acknowledgments.}} 
We thank Diego Blas, Sergei Dubovsky, Matthew Reece, and especially Joshua Foster and Nick Rodd for helpful discussions. We thank Giulio Dainelli and Mario Reig
for comments on the manuscript. 
J.B. is supported by the Simons Junior Fellowship. This research used the Lawrencium computational cluster resource provided by the IT Division at the Lawrence Berkeley National Laboratory (supported by the Director, Office of Science, Office of Basic Energy Sciences, of the U.S. Department of Energy under Contract No. DE-AC02-05CH11231). This work made use of GPT Astra and Claude for assistance with code and for proofreading the manuscript. The author validated all results and takes full responsibility for all content.

\bibliography{transition_line_note}

\clearpage
\appendix

\section{Numerical treatment of cloud evolution}
\label{dh:app:ladderode}\label{dh:app:ladder}

Here we give additional details on our numerical treatment of the BH cloud evolution. We largely follow the multilevel formalism of Ref.~\cite{fr}.

We first list the levels and channels we include and give the equations we integrate. We then discuss our treatment of resonantly enhanced scatterings. Next we verify that our results are unaffected by the levels we omit and by possible shifts of the level energies due to the cloud's own gravity. Finally we give further details on the effect of the quartic self-interaction.

\subsection{Cloud levels and channels}
For all couplings $0.04\le\alpha_0 \le 0.45$ and natal spins $0.05\le\chi_0\le0.99$, we follow each BH in one continuous evolution.
We evolve the 33 levels
\begin{align}
\mathcal L={}&\{211,322,433,655,766\}\nonumber\\
 &\cup\{n44:5\leq n\leq20\}\nonumber\\
 &\cup\{n88:9\leq n\leq20\}.
\label{dh:eq:ladderlevels}
\end{align}
The SG scattering channels among them, $\sim1.7\times10^4$ in total, fall into two groups, according to whether the second outgoing scalar is absorbed by the BH or escapes to infinity.
Examples are
\begin{equation}
\begin{aligned}
&322+322\to n44+{\rm BH},\quad 322+322\to433+{\rm BH},\\
&n44+n'44\to n88+{\rm BH},\\
&n44+n'44\to322+\infty,\quad 433+544\to322+\infty.
\end{aligned}
\label{dh:eq:channellist}
\end{equation}
We stop the evolution when the 433 occupation exceeds $10^{-6}GM_0^2$.

\subsection{Cloud and BH evolution equations}
For a level $a=(n_a,\ell_a,m_a)$, we compute its energy $\omega_a$ as in \eqref{dh:eq:levels} and we calculate its SR growth rate $\Gamma_a=2\operatorname{Im}\omega_a$ exactly, by solving the Klein--Gordon equation on the Kerr background~\cite{leaver,dolan}.  We also denote by $\Gamma_a^{\rm ann}$ the pair-annihilation coefficient, by $R_\sigma$ the event rate of the SG scattering $\sigma=c+d\to b+X$, and by $R^{\rm GW}_{a\to b}$ that of the GW transition $a\to b$.

Accounting for SR, the SG scatterings, pair annihilation into GWs, and GW transitions between levels, the occupations and the BH mass and angular momentum evolve as~\cite{fr}\footnote{We write the SR term as $\Gamma_aN_a$ for every level and start each level with one particle. Under SR alone, our $N_a$ then equals $N_a+1$ of an evolution that includes spontaneous emission, $\Gamma_a(N_a+1)$, and starts from an empty level, a difference of one particle.}
\begin{align}
\dot N_a={}&\Gamma_aN_a+\sum_\sigma\nu_{a\sigma}R_\sigma
 -2\Gamma_a^{\rm ann}N_a^2\nonumber\\
 &+\sum_b(R^{\rm GW}_{b\to a}-R^{\rm GW}_{a\to b}),
\label{dh:eq:ladderode}\\
\dot M={}&-\sum_a\omega_a\Gamma_aN_a
 +\sum_{\sigma\in{\rm abs}}\omega_{X,\sigma}R_\sigma,\nonumber\\
\dot J={}&-\sum_am_a\Gamma_aN_a
 +\sum_{\sigma\in{\rm abs}}m_{X,\sigma}R_\sigma.
\label{dh:eq:ladderbh}
\end{align}
Here
\begin{align}
\nu_{a\sigma}&=\delta_{ab}-\delta_{ac}-\delta_{ad},\nonumber\\
\omega_X&=\omega_c+\omega_d-\omega_b,\nonumber\\
m_X&=m_c+m_d-m_b.
\label{dh:eq:nuomegam}
\end{align}
The sums over $\sigma\in{\rm abs}$ run over the channels in which $X$ is absorbed by the BH.

To write the rates of each channel explicitly, let us define the rescaled occupations $x_a=N_a/(GM_0^2)$, the BH mass ratio $u=M/M_0$ and the angular momentum $j=J/(GM_0^2)$, so that $\alpha=\alpha_0u$, $\chi=j/u^2$ and $\mu=\alpha_0/(GM_0)$. We also define $r_\sigma=R_\sigma/(GM_0^2)$ and $r^{\rm GW}_{a\to b}=R^{\rm GW}_{a\to b}/(GM_0^2)$. The rates of the absorption, escape and GW channels are then~\cite{fr}
\begin{align}
r^{\rm abs}_{cd\to b}&=A_{cdb}\frac{\alpha^7\mu}{u^4}
 x_cx_d(x_b+(GM_0^2)^{-1}),\nonumber\\
r^{\rm esc}_{cd\to b}&=c_{cdb}\frac{\alpha^4\mu}{u^4}
 x_cx_d(x_b+(GM_0^2)^{-1}),\nonumber\\
r^{\rm GW}_{a\to b}&=\frac{C_{ab}}{k_{ab}}
 \frac{\alpha^{p_{ab}}\mu}{u^2}x_a(x_b+(GM_0^2)^{-1}).
\label{dh:eq:ladderchannels}
\end{align}
Here $A_{cdb}$, $c_{cdb}$ and $C_{ab}$ are dimensionless coefficients which we specify below, $k_{ab}=(\omega_a-\omega_b)/(\mu\alpha^2)$ is the transition energy in units of $\mu\alpha^2$, and $p_{ab}=8$ ($10$) for mass-quadrupole (current-quadrupole and mass-octupole) transitions.

\subsection{Absorption, escape and GW emission coefficients}\label{dh:app:ladcoef}

We now describe how we compute the absorption, escape and GW coefficients $A_{cdb}$, $c_{cdb}$ and $C_{ab}$ of \eqref{dh:eq:ladderchannels}. In the case of SG-driven absorption and escape, our rates are leading order in $\alpha$ (see Sec.~\ref{dh:sec:relcorr} for a discussion of relativistic corrections).

\textit{Absorption.} The absorption coefficient of a channel $c+d\to b+{\rm BH}$ in \eqref{dh:eq:ladderchannels} is the sum over the partial waves $(\ell_X,m_X)$ allowed for the partner~\cite{fr},
\begin{equation}
A_{cdb}=2\widetilde r_+\sum_{\ell_X}f_{\ell_Xm_X}|\widetilde g_{cdb,\ell_X}|^2,
\label{dh:eq:Acdb}
\end{equation}
where $f_{\ell_Xm_X}$ is the absorption factor of the partner wave and $\widetilde g_{cdb,\ell_X}$ is the amplitude of the channel, regularized near resonances as described in the next subsection. We use $f_{00}=1$. We keep the lowest allowed partner wave of every channel and all waves with $\ell_X\le4$, and for $\ell_X\ge1$ we use the leading-order absorption factor of Refs.~\cite{detweiler,fr}, which depends on the BH spin. For every channel we compute the leading-order amplitude $g_{cdb,\ell_X}$ as in Ref.~\cite{fr}, with the BH recoil subtracted.

\textit{Escape.} We calculate the leading-order escape coefficients $c_{cdb}$ as in Ref.~\cite{fr}.

\textit{GW emission.} Our evolution radiates in every mass-quadrupole line among the levels of \eqref{dh:eq:ladderlevels} and the current-quadrupole and mass-octupole lines $322\to211$ and $433\to322$. For the $n44\to322$ lines, which carry most of the energy, we compute $C_n\equiv C_{n44,322}$ from the Teukolsky equation on the Kerr background, as in Ref.~\cite{omiya}. Its dependence on the BH spin is weak, and we evaluate it at the 322 threshold spin $\chi_2$, toward which the BH is driven while 322 dominates. For the other lines we compute the leading-order coefficients $C_{ab}$~\cite{arvanitaki_dubovsky,abh,bgls}. 
For mass-quadrupole lines the quadrupole formula~\cite{arvanitaki_dubovsky,abh} gives
\begin{equation}
C_{ab}=\frac{16\pi}{75}\,k_{ab}^6\sum_{m}\left|\int_0^\infty R_aR_b\,x^4\,\dd x\int Y_b^*Y_aY_{2m}^*\,\dd\Omega\right|^2,
\label{dh:eq:quadcoef}
\end{equation}
where $R_a(x)$ is the hydrogenic radial wavefunction of level $a$, with $x=\mu\alpha r$ and $\int R_a^2x^2\dd x=1$, and $Y_a\equiv Y_{\ell_am_a}$. 

\subsection{Resonantly enhanced scatterings}\label{dh:app:resonance}
A scattering rate is resonantly enhanced when the absorbed partner's energy nearly matches that of a bound level~\cite{bgls,fr}. For example, in $n44+n'44\to n88+{\rm BH}$ the degenerate hydrogenic spectrum gives the partner nearly the energy of the level $n'00$. Ref.~\cite{fr} regularized these resonances by including the width of this level, which the BH absorbs.
 
Following Ref.~\cite{fr}, we write the amplitude $\widetilde g_{cdb,\ell_X}$ of the channel $c+d\to b+{\rm BH}$ as a smooth part plus a pole at each nearby level $q$, with residue $\mathcal R_q$ set by the overlap of the partner's source with level $q$~\cite{fr}, energy mismatch $\Delta_q$ between the partner and level $q$, and a width $\gamma_q$ (both in units of $\mu\alpha^2$) set by how fast the BH absorbs that level. At the instantaneous $\alpha$ and $\chi$ we regularize the amplitude of the absorption channels as
\begin{align}
 \widetilde g_{cdb,\ell_X}
 &=g^{\rm reg}_{cdb,\ell_X}
 +\sum_{q}\frac{\mathcal R_{q,cdb,\ell_X}}
 {\Delta_q+i\gamma_q},\nonumber\\
 \Delta_q&=\Delta_q^{(0)}+\alpha^2D_q^{\rm fs}{}+\alpha^3\chi D_q^{\rm hf},\nonumber\\
 \gamma_q&=\frac{-\operatorname{Im}\omega_{q\ell_Xm_X}}{\mu\alpha^2}.
\label{dh:eq:ladderpole}
\end{align}
The sum runs over the level $q$ nearest in energy to the partner and up to three levels on either side of it, in each partial wave. Above, $g^{\rm reg}_{cdb,\ell_X}$ is the leading-order amplitude $g_{cdb,\ell_X}$ with the pole terms $\mathcal R_q/\Delta_q^{(0)}$ of these levels removed. $\Delta_q^{(0)}$ is the Newtonian mismatch, $D_q^{\rm fs}$ is the fine-structure correction and $D_q^{\rm hf}$ the spin-dependent hyperfine correction to the mismatch~\cite{spectra,fr}, and $\gamma_q$ follows from the leading-order absorption rate of Ref.~\cite{detweiler}, evaluated at the Bohr frequency of level $q$. At large $\alpha_0$ the widths are modified by relativistic corrections~\cite{fr}, which we do not compute in this work. A full calculation would instead obtain the position, width and strength of the pole directly, using the exact Kerr level energies and Green's functions~\cite{Guo:2026qfb,Cannizzaro:2025vpb}. We have verified, however, that halving or doubling every $\gamma_q$ changes the detectable mass ranges negligibly. 

\begin{figure*}[t]
\centering
\includegraphics[width=0.98\textwidth]{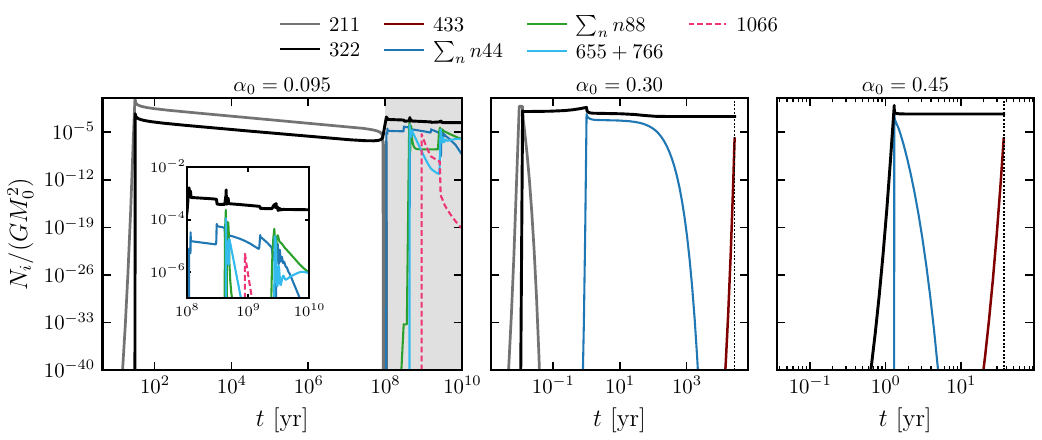}
\caption{Time evolution of a BH cloud with $M_0=10M_\odot$ and $\chi_0=0.9$, before the 433 level grows. Occupation numbers for $\alpha_0=0.095$ (\textit{left}), $0.3$ (\textit{middle}), and $0.45$ (\textit{right}). We show the sum of the $n44$ and $n88$ levels over all $n\le20$. The inset zooms in on the shaded late epoch at $\alpha_0=0.095$. 
We also mark the maximal time for which we follow the BH evolution when $N_{433}=10^{-6}GM_0^2$ (dotted). We show the most populated level that our fiducial calculation omits (dashed), from an evolution that includes it. 
}
\label{dh:fig:pre433levels}
\end{figure*}

\begin{figure}[t]
\centering
\includegraphics[width=0.96\columnwidth]{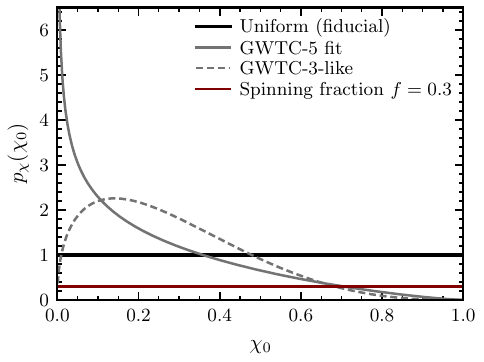}
\caption{Natal-spin distributions used in the DECIGO and BBO forecasts. As an alternative to the fiducial uniform distribution we consider fits to the spins of merging BHs, from GWTC-5~\cite{nsw} and GWTC-3~\cite{gwtc3_population}, and a variation where a fraction $f=0.3$ of BHs are born spinning with uniformly distributed spins.}
\label{dh:fig:natalspins}
\end{figure}

\subsection{Tests of omitted levels and level shifts}\label{dh:app:validation}
We now verify two approximations of our numerical treatment of the cloud evolution: that the levels we do not evolve can be neglected, and that the shifts of the level energies caused by the cloud's own gravity do not change the scattering rates appreciably.
\subsubsection{Omitted levels}

Let us first ask whether omitting other levels beyond those in \eqref{dh:eq:ladderlevels} changes the GW power in the $322\to211$ and $n44\to322$ lines, and whether the omitted levels give non-negligible transition radiation.

To do so, we first take the time evolutions of the cloud levels and of the BH, for $\alpha_0=0.05$--$0.45$ and $\chi_0=0.5$, $0.7$, $0.9$ and $0.99$, up to the time at which the 433 occupation first exceeds $10^{-6}GM_0^2$, where we stop following each cloud. On top of these histories we evolve the occupation of each of the $\sim650$ levels with $n\leq20$, $\ell\leq8$ and $m\geq0$. To simplify the calculation we allow the evolved levels to feed each additional level, but do not include the backreaction from additional levels. Except for two groups of levels, every level stays below $10^{-8}GM_0^2$.
The most populated of these levels is shown as a dashed curve for those clouds in Fig.~\ref{dh:fig:pre433levels}.
For these two groups we then compute the evolution including the backreaction. The groups we identify are: 

\textit{(i)} 422, 522 and 622. These are fed through $211+211\to n22+{\rm BH}$. Adding 422, 522 and 622 to the evolution changes the lines we include by less than $10^{-6}$. 

\textit{(ii)} Levels that fill only near a resonance. As the BH mass and spin change during the evolution, the mismatch $\Delta_q$ of a channel in \eqref{dh:eq:ladderpole} can pass through zero, and the level that channel feeds then grows for a short time. This happens only in narrow ranges of $\alpha$. The strongest cases are $544+544\to877+{\rm BH}$ at $\alpha\simeq0.226$--$0.228$, $322+944\to965+{\rm BH}$ at $\alpha\simeq0.154$--$0.159$, and $544+544\to866+{\rm BH}$ at $\alpha\simeq0.385$--$0.395$. In the first two, 877 and 965 reach $\sim3\times10^{-3}$ and $\sim10^{-4}GM_0^2$, and the energy in the $n44\to322$ lines changes by up to $\sim40\%$. In the third, 866 can take up to half of the 544 occupation. 
We find that including group (ii) changes the SNR by less than $\sim1\%$. 

Lastly, we verify that the omitted levels radiate negligibly. The new lines together carry $\lesssim10^{-6}$ of the energy in the $n44\to322$ lines.

\subsubsection{Effect of the cloud's gravity on resonantly enhanced rates}

Our cloud evolution does not include the shifts of the level energies caused by the cloud's own gravity~\cite{may_east,takahashi,cannizzaro_relpt,zyg}. These shifts move the mismatch $\Delta$ in \eqref{dh:eq:ladderpole}, so resonantly enhanced rates are the most sensitive to them. To test the effect of the shifts, we add to the frequency of each level $a$ the shift $-\mu\alpha^2\sum_bq_bT_{ab}$, at first order in the masses $q_bM$ of the occupied levels $b$. Here $\mu\alpha^2q_bT_{ab}$ is the extra binding energy that a scalar in level $a$ gets from the gravity of the scalars in level $b$. We compute $T_{ab}$ from the hydrogenic wavefunctions.\footnote{Besides the Newtonian potential of level $b$, which agrees with Refs.~\cite{may_east,takahashi}, it contains an exchange term and the recoil of the BH~\cite{fr}.}
Including these shifts in the evolution for birth couplings up to $\alpha_0=0.45$, the time-averaged rates change by
$\lesssim20\%$, with negligible changes to the detectable mass ranges.
Our evolution also omits other minor effects of the cloud's gravity, e.g., that it deforms the level wavefunctions and suppresses scatterings in which the scalar leaves with little energy, such as $322+322\to211+\infty$.

\subsection{Contact corrections from the quartic}\label{dh:app:quartic}
In Sec.~\ref{dh:sec:quartic} we argue that the quartic self-interaction is unimportant over our mass range, and our fiducial evolution omits it. Here we elaborate on the calculation of its correction to the rates of our network referenced there. In the nonrelativistic limit the quartic is a contact interaction, which adds a local term to the source that drives the partner in each channel $i$: $S_i=S_i^{(\rm g)}+\kappa\,S_i^{(\rm c)}$. Ref.~\cite{fr} combines the two sources in this way for $211+211\to322+{\rm BH}$ and $322+322\to211+\infty$. We do the same for every channel that adds particles to or removes them from the $n44$ levels (see Ref.~\cite{bgsw} for a more complete treatment, which includes both interactions in every channel of a larger network). Above, $S_i^{(\rm g)}$ is the gravitational source in the frame of the recoiling BH,
and $S_i^{(\rm c)}=-\sum F_AF_BF_k^*$, with $F$ the hydrogenic wavefunctions of the parent levels $A$, $B$ and the final level $k$, summed over the same orderings. Propagating $S_i$ with the hydrogenic Green's function of the partner, as Ref.~\cite{fr} does for $S_i^{(\rm g)}$, gives the amplitude $A_i^{(\rm g)}+\kappa A_i^{(\rm c)}$, with $\kappa=\pi c\,(\alpha M_{\rm Pl}/f_a)^2$, and hence the rate
\begin{equation}
\Gamma_i=\Gamma_i^{\rm (g)}\,|1+\kappa\,r_i|^2,\qquad r_i\equiv A_i^{(\rm c)}/A_i^{(\rm g)},
\label{dh:eq:qcddelta}
\end{equation}
where $\Gamma_i^{\rm (g)}$ is the SG rate that our evolution uses for channel $i$. 
For escape channels the rate instead sums $(A_i^{(\rm g)}+\kappa A_i^{(\rm c)})^2$ over the partner's angular momenta.

\section{Supplementary figures}\label{dh:app:results}
\begin{figure*}[t]
\centering
\includegraphics[width=0.96\textwidth]{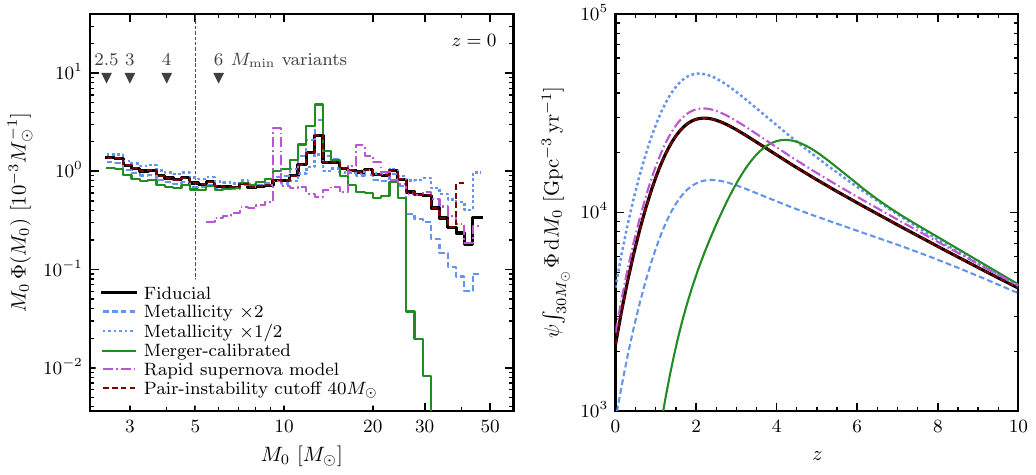}
\caption{BH population properties. \textit{Left}: birth-mass distribution of BHs, $\mathrm{d}N/\mathrm{d}\ln M_0$, per $10^3M_\odot$ of stellar mass formed. We show our fiducial cosmic population at $z=0$ (black), which assumes a minimum BH mass $M_{\min}=5 M_\odot$ (dashed gray). We also consider alternate $M_{\min}$ (triangles). We include a subset of the variants that we test: metallicity scaled by a factor of 2 or 1/2 relative to our fiducial model, a metallicity history fitted to GW mergers~\cite{neijssel19}, the rapid supernova model of Ref.~\cite{fryer12}, and a $40M_\odot$ pair-instability cutoff. \textit{Right}: cosmic birth rate per comoving volume of BHs heavier than $30M_\odot$, as a function of redshift. The lowest detectable axion mass $\mu$ is set by the heaviest of these BHs, near the $45M_\odot$ cutoff (Fig.~\ref{dh:fig:contrib}).}
\label{dh:fig:popinputs}
\end{figure*}

\begin{figure*}[t]
\centering\includegraphics[width=\textwidth]{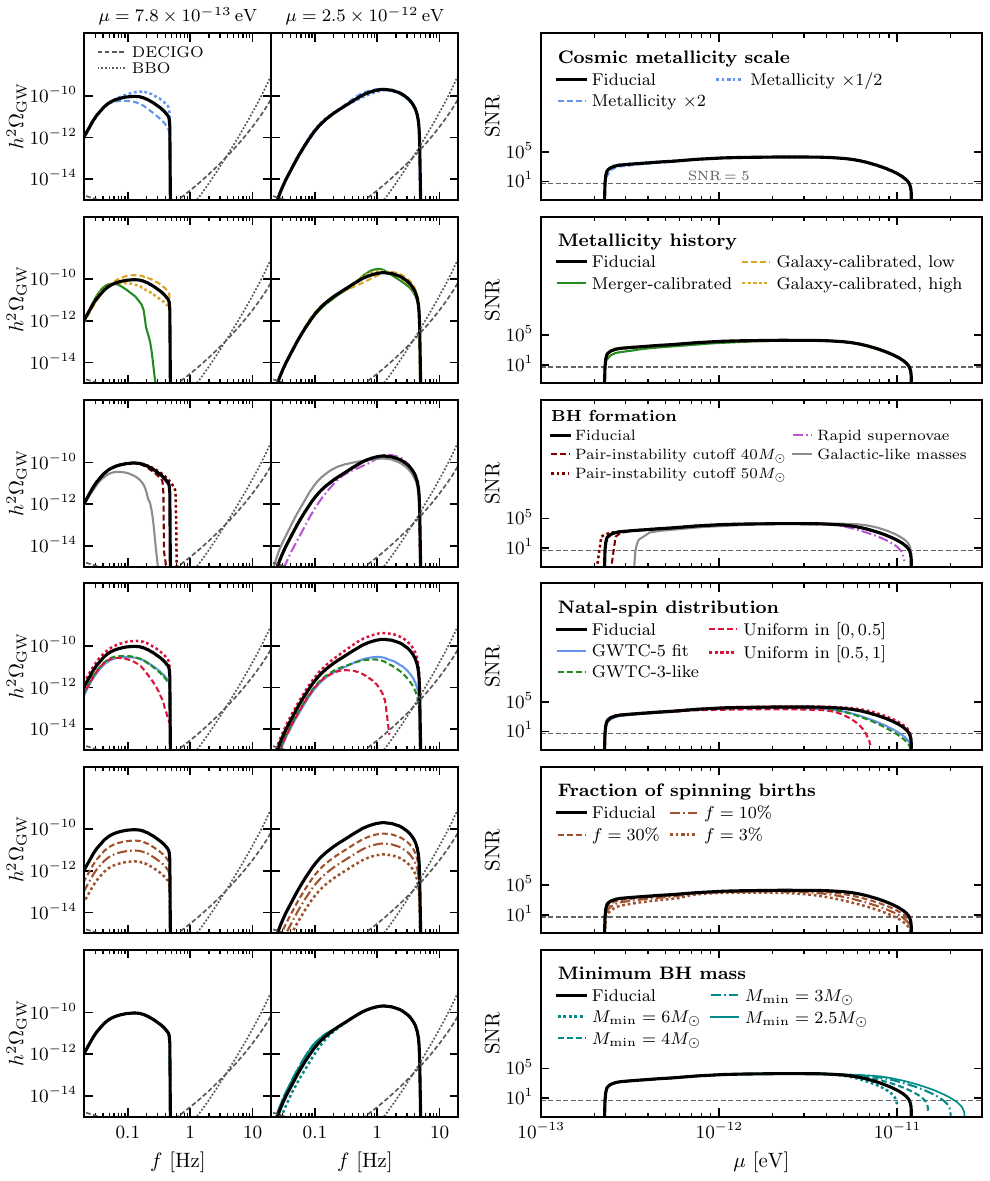}
\caption{Dependence of the extragalactic transition background on the BH population model, which we vary by modifying one ingredient at a time relative to the fiducial model (black). \textit{Left}: GW spectra at $\mu=7.8\times10^{-13}$ and $2.5\times10^{-12}\,$eV with the DECIGO (dashed) and BBO (dotted) power-law-integrated sensitivities for $\mathrm{SNR}=5$. \textit{Right}: DECIGO cross-correlation SNR (BBO behaves similarly).
}
\label{dh:fig:bkgvariants}
\end{figure*}

\begin{figure*}[t]
\centering\includegraphics[width=\textwidth]{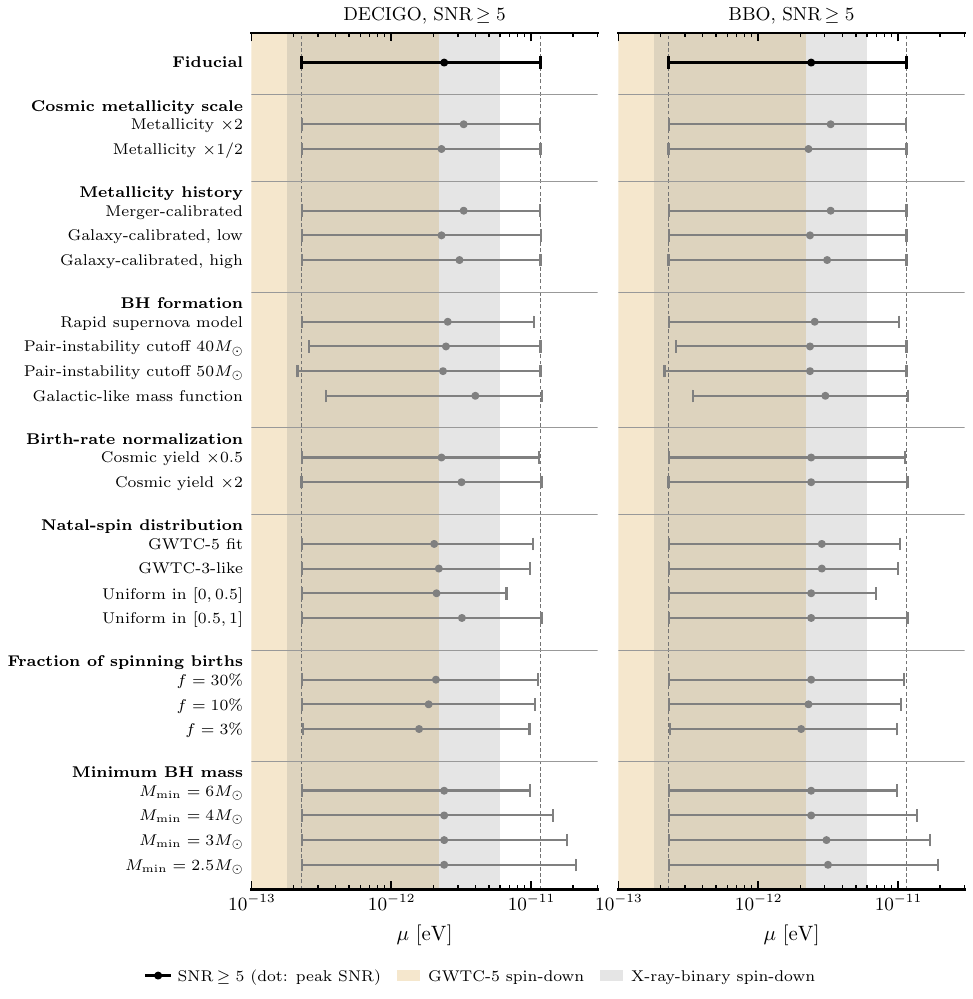}
\caption{QCD axion mass reach of the extragalactic background search under systematic variations of the BH population model. We show the mass intervals (bars, with dots marking the peak SNR) in which DECIGO (\textit{left}) and BBO (\textit{right}) detect the extragalactic background ($\mathrm{SNR}\ge5$), changing one population property at a time (gray) from the fiducial model described in Sec.~\ref{dh:sec:population} (black, with dashed lines marking the fiducial interval). We show the conservative spin-down exclusions from GWTC-5 binary-BH spins~\cite{nsw} and from X-ray binaries~\cite{wm,hoof} (shaded). 
}
\label{dh:fig:reachvariants}
\end{figure*}

\begin{figure*}[t]
\centering\includegraphics[width=\textwidth]{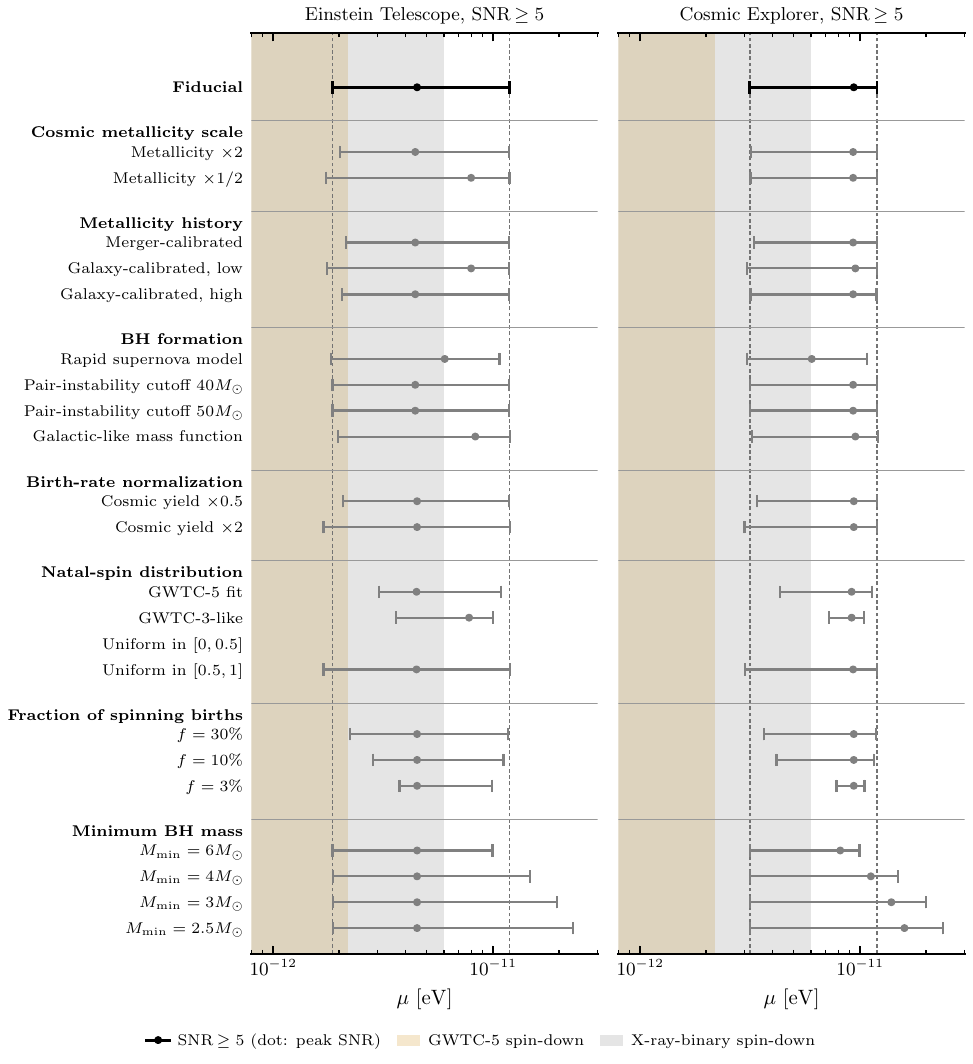}
\caption{As in Fig.~\ref{dh:fig:reachvariants}, but for Einstein Telescope (\textit{left}) and Cosmic Explorer (\textit{right}). See Sec.~\ref{dh:sec:ground}. Rows without a bar have no detection.}
\label{dh:fig:reachvariantsground}
\end{figure*}

\begin{figure*}[t]
\centering\includegraphics[width=0.8\textwidth]{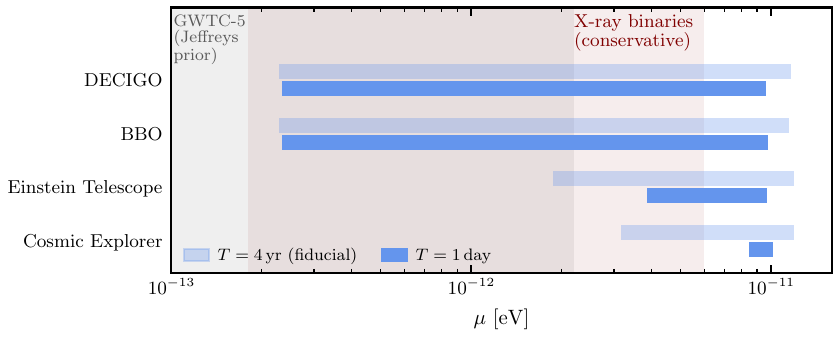}
\caption{Ranges of axion mass in which DECIGO, BBO, Einstein Telescope and Cosmic Explorer detect the stochastic GW background with $\mathrm{SNR}\ge5$, for $T=4\,$yr and $T=1\,$day. Shaded regions are as in Fig.~\ref{dh:fig:bkgreach}.}
\label{dh:fig:reach1day}
\end{figure*}

\begin{figure*}[t]
\centering
\includegraphics[width=\textwidth]{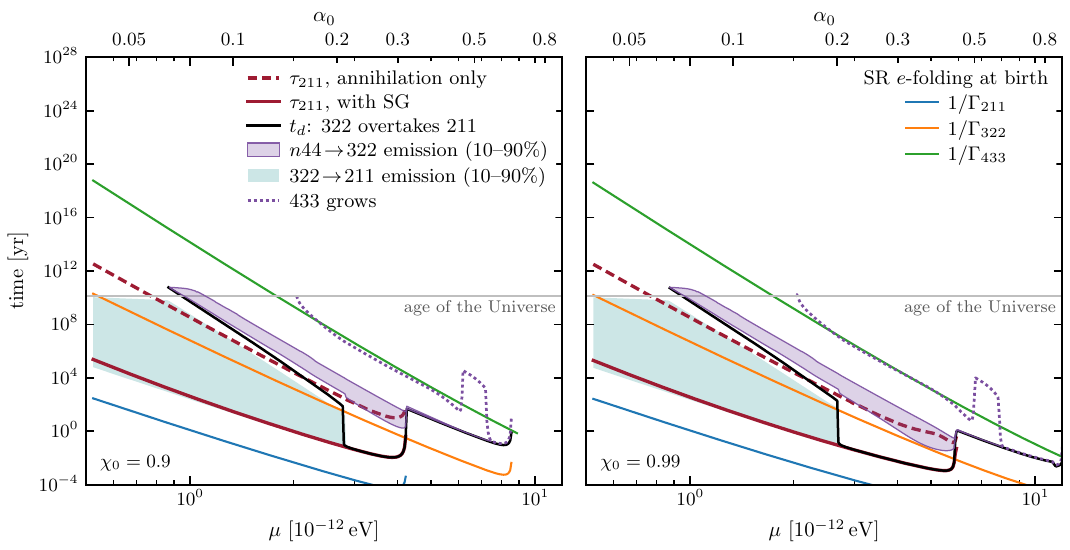}
\caption{Timescales (measured from birth) of a single BH, with birth mass $M_0=10M_\odot$ and natal spin $\chi_0=0.9$ (\textit{left}) or $\chi_0=0.99$ (\textit{right}). The top axis gives the birth coupling $\alpha_0$. We show the SR $e$-folding times $1/\Gamma$ of the 211, 322 and 433 levels at birth (thin lines), and the time $\tau_{211}$ at which the 211 cloud has lost $90\%$ of its peak occupation (maroon), with SG (solid) or with annihilation alone (dashed). At masses for which SR growth of 211 occurs, we plot the time $t_d$ at which 322 overtakes 211 and the $n44$ levels begin to fill. Above the 211 threshold, $t_d$ instead marks when the 322 occupation reaches $10^{-5}GM_0^2$. Note that $t_d$ drops at the end of a sustained attractor phase, and rises where the BH spins too slowly for 211 to grow. The span of times by which $10\%$ and $90\%$ of the $322\to211$ ($n44\to322$) energy has been emitted in GWs is shaded in teal (purple). We also indicate at which point we stop following the evolution, when the 433 level grows (dotted). The age of the Universe is shown for reference (gray). }

\label{dh:fig:timescales}
\end{figure*}

\begin{figure*}[t]

\centering
\includegraphics[width=\textwidth]{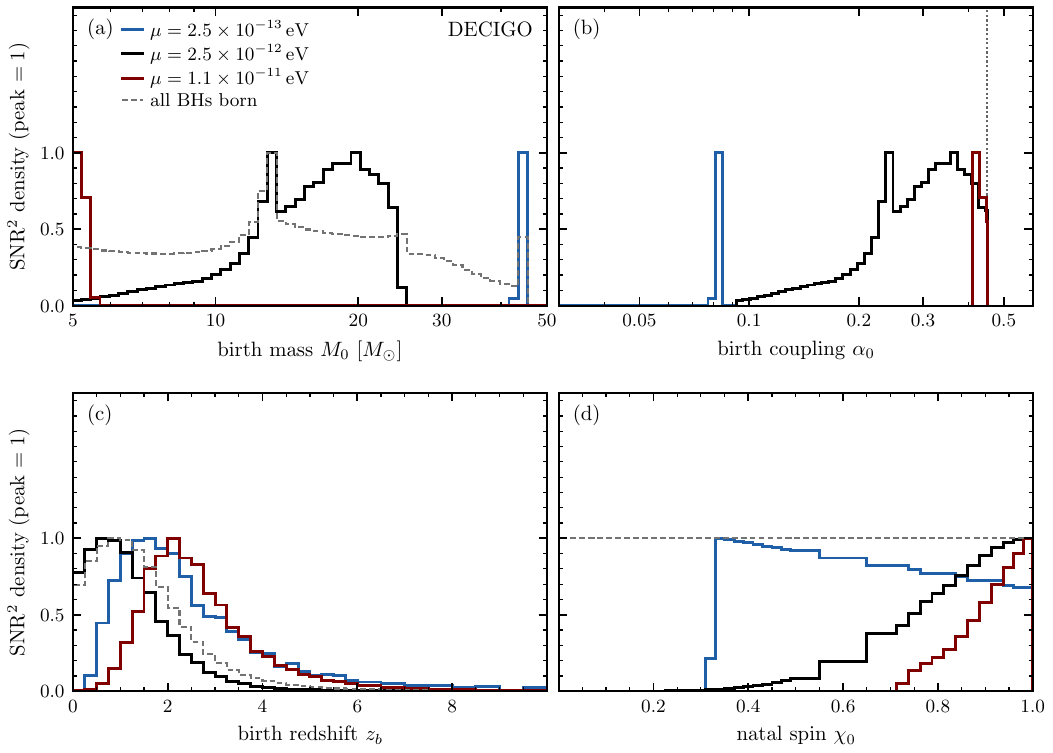}
\caption{The distribution of BHs dominating the detectable stochastic signal, for each initial condition. We indicate the distribution of the squared cross-correlation SNR, \eqref{dh:eq:bgsnr}, for the DECIGO search from BHs of given \textit{(a)} birth mass $M_0$, \textit{(b)} birth coupling $\alpha_0$, \textit{(c)} birth redshift $z_b$ and \textit{(d)} natal spin $\chi_0$. We show these distributions for $\mu=2.5\times10^{-13}$, $2.5\times10^{-12}$ and $1.1\times10^{-11}\,$eV, near the lower edge, near the peak and near the upper edge of the detectable mass range, respectively. We attribute the contribution of each frequency to $\mathrm{SNR}^2$ to the BHs that produce the background there, in proportion to their share of its power. We plot the distributions as densities per unit $\ln M_0$, $\ln\alpha_0$, $z_b$ or $\chi_0$, normalized such that the maximum is unity for ease of visualization. For comparison, we show how many BHs are born at each mass, redshift or spin (dashed), regardless of whether they contribute to the signal. The distributions end at our cut $\alpha_0=0.45$ (dotted).}
\label{dh:fig:contrib}
\end{figure*}

\begin{figure*}[t]
\centering
\includegraphics[width=\textwidth]{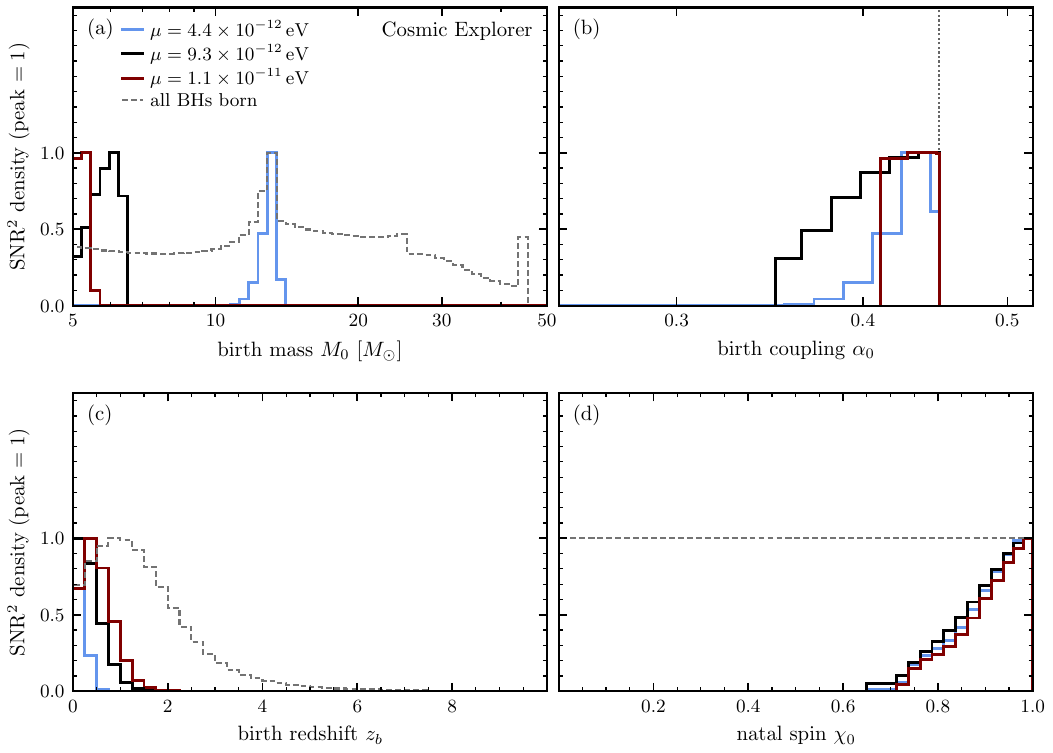}
\caption{As in Fig.~\ref{dh:fig:contrib}, but for Cosmic Explorer, at the axion masses indicated in the legend.}
\label{dh:fig:contribground}
\end{figure*}

\begin{figure*}[t]
\includegraphics[width=\textwidth]{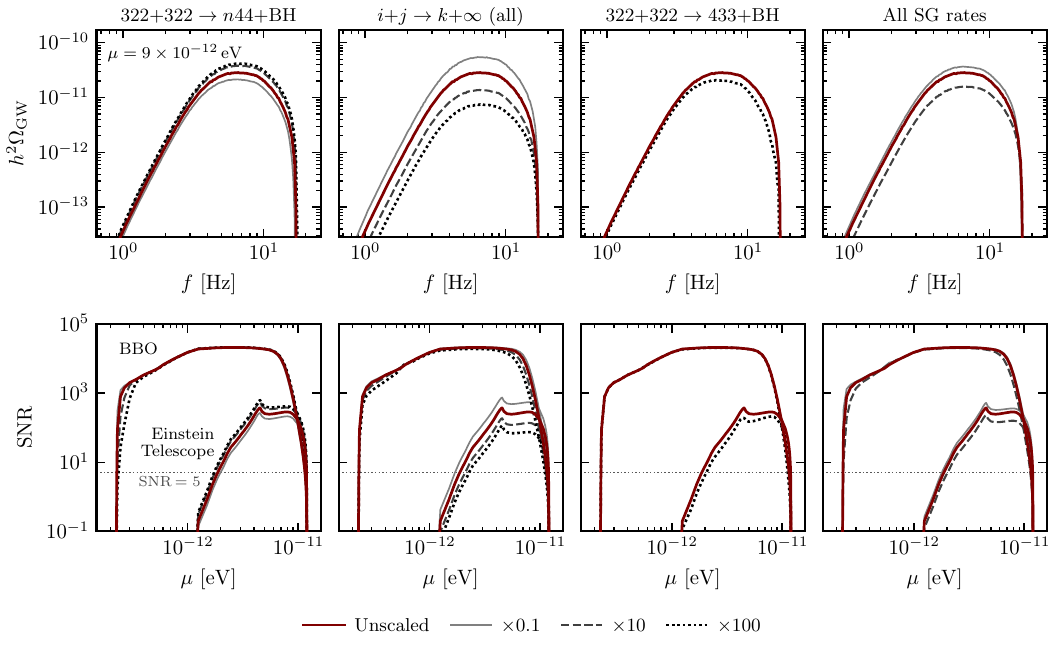}
\caption{\textit{Top}: for an axion mass $\mu=9\times10^{-12}\,{\rm eV}$, the stochastic GW signal $h^2\Omega_{\rm GW}$, varying the SG rates. To assess the impact of relativistic corrections for clouds born at $\alpha_0\le0.45$, we
multiply these rates by constant factors relative to their leading-order values. Each column scales one family of rates by a common factor (see legend), with all other rates unscaled: $322+322\to n44+{\rm BH}$, all escape channels $i+j\to k+\infty$, $322+322\to433+{\rm BH}$ (the factors 0.1 and 10 coincide with the unscaled curve), or all SG rates together. \textit{Bottom}: the SNR for BBO and Einstein Telescope as a function of $\mu$.}
\label{dh:fig:ratevariants}
\end{figure*}

This appendix collects the following supplementary figures: 
\begin{itemize}
\item Figure~\ref{dh:fig:natalspins} plots the natal-spin distributions that we test.
\item Figure~\ref{dh:fig:popinputs} shows the birth-mass distribution and the birth rate of heavy BHs for a subset of the variants that we test.
\item Figure~\ref{dh:fig:bkgvariants} shows the GW spectra at two axion masses and the cross-correlation SNR for each systematic variation of the BH population model.
\item Figure~\ref{dh:fig:reachvariants} shows, for each variation of the BH population model, the range of axion masses over which DECIGO and BBO detect the stochastic signal with $\mathrm{SNR}\ge5$.
\item Figure~\ref{dh:fig:reachvariantsground} shows the same for Einstein Telescope and Cosmic Explorer.
\item Figure~\ref{dh:fig:reach1day} compares the detectable mass ranges of the four detectors for observing times of $4\,$yr and one day.
\item Figure~\ref{dh:fig:timescales} gives, as a function of gravitational coupling at BH birth, the characteristic timescales of a single cloud.
\item Figure~\ref{dh:fig:contrib} shows how the cross-correlation SNR is distributed over the birth mass, birth coupling, birth redshift and natal spin of the BHs that produce the stochastic GW signal.
\item Figure~\ref{dh:fig:contribground} shows the same for Cosmic Explorer.
\item Figure~\ref{dh:fig:ratevariants} shows the stochastic GW background spectrum and the SNR as we vary the SG scattering rates, to assess the impact of relativistic corrections.
\end{itemize}

\clearpage

\end{document}